%% file: main.tex
\documentclass[11pt]{article}

\input{./init}

\title{Parton distribution functions from Gaussian processes:\\ a Bayesian determination from Deep-Inelastic Scattering data}
\author[a]{Luigi Del Debbio}
\author[b]{Tommaso Giani}
\author[c]{Luca Mantani}
\author[d]{Maria Ubiali}
\affil[a]{Higgs Centre for Theoretical Physics, School of Physics and Astronomy,
Peter~Guthrie~Tait~Road, Edinburgh EH9 3 FD, United Kingdom.}
\affil[b]{Dipartimento di Fisica, Universit\`a degli Studi di Torino and INFN, Sezione di Torino, Via Pietro Giuria 1, I-10125 Torino, Italy}
\affil[c]{
Instituto de Física Corpuscular (IFIC), Universidad de Valencia-CSIC, E-46980 Valencia, Spain}
\affil[d]{DAMTP, University of Cambridge, Wilberforce Road, Cambridge CB3 0WA, United Kingdom}

\date{}

\begin{document}

\maketitle

\begin{abstract}
We present a determination of the parton distribution functions (PDFs) of the proton from
deep-inelastic scattering (DIS) data based on Gaussian processes (GPs), implemented in the
open-source \texttt{colibri} framework.
Each of the eight independent PDF combinations in the evolution basis 
is described by a GP with a polynomial mean function and a non-stationary kernel,
for a total of 40 hyperparameters. Momentum and valence sum rules and the kinematic limit
are imposed by conditioning the GPs on them as linear constraints, and positivity is
included as additional information on the hyperparameters.
Since DIS predictions are linear in the PDFs, the GP posterior can be computed analytically
for fixed hyperparameters, and the inference reduces to sampling the hyperparameters from
their marginal posterior with nested sampling algorithms; PDF uncertainties then account
for both the GP covariance and the spread over hyperparameters.
We validate the methodology with closure tests and apply it to the full DIS dataset at
approximate N$^3$LO, including missing and incomplete higher-order uncertainties,
comparing the results with those of the NNPDF methodology, using identical
theory and data.
We find that the GP uncertainties are faithful, and slightly conservative, in the region
constrained by the data, and that the GP and NNPDF determinations agree in this region, 
in terms of both PDF central values and uncertainties, 
with a slightly better $\chi^2$ for the GP. Differences in the extrapolation
regions reflect the different assumptions of the two models, which in the GP case are
explicit and encoded in the prior.
\end{abstract}

\clearpage
\tableofcontents
\clearpage

\section{Introduction}
\label{sec:intro}
\input{intro}

\section{The colibri framework}
\label{sec:colibri}
\input{colibri}

\section{Bayesian approach and Gaussian processes}
\label{sec:gp}
\input{gp}

\section{GP model, theoretical constraints and priors}
\label{sec:model_constraints}
\input{model}

\section{Validation via closure tests}
\label{sec:closure}
\input{results_ct}

\section{Real data analysis and comparison with the NNPDF methodology}
\label{sec:realdata}
\input{results_real_data}

\section{Conclusions}
\label{sec:conclusions}
\input{conclusions}

\appendix

\section{Numerical implementation of the likelihood}
\label{app:likelihood}
\input{likelihood_implementation}

\bibliographystyle{UTPstyle}
\bibliography{biblio}

\end{document}

%% file: init.tex
\usepackage{amsmath}
\usepackage{amsfonts}
\usepackage{amssymb}
\usepackage{wasysym}
\usepackage{authblk}
\usepackage{dsfont}
\usepackage{pifont}
\usepackage{booktabs}
\usepackage{tabularx}
\usepackage{siunitx}
\usepackage{graphicx}
\usepackage{epstopdf}
\usepackage{epsfig}
\usepackage{framed}
\usepackage{makeidx}
\usepackage{simplewick}
\usepackage{hyperref}
\usepackage{placeins}
\usepackage{bbold}
\usepackage[font=small,labelfont=bf]{caption}
\usepackage{tikz}
\usepackage{tcolorbox}

\usetikzlibrary{positioning}
\usetikzlibrary{arrows}
\usetikzlibrary{colorbrewer}

\DeclareSIUnit{\barn}{b}

\newcommand{\mbx}{\mathbf{x}}
\newcommand{\mbm}{\mathbf{m}}
\newcommand{\mbf}{\mathbf{f}}
\newcommand{\covthdat}{C_{YT}}

\newcommand{\ndata}{N_{\rm data}}

\newcommand{\FKtab}{(\mathrm{FK})}
\newcommand{\FKtabT}{(\mathrm{FK})^T}

\graphicspath{{./figures/}}

\let\oldmarginpar\marginpar
\renewcommand{\marginpar}[1]{\oldmarginpar{\sffamily\scriptsize #1}}

%% file: intro.tex
Many problems in physics require the reconstruction of a continuous function
from a finite number of noisy and indirect measurements. Machine-learning (ML)
techniques are increasingly employed to tackle such inverse problems.
For these applications a central value alone is of limited use: the uncertainty
attached to the reconstructed function is equally important, since it controls how
the result propagates to theoretical predictions and how much it can be trusted
in downstream analyses.
This is particularly relevant in high-energy physics, where the size of modern
datasets makes systematic effects the limiting factor, and where a faithful
uncertainty quantification (UQ) is a prerequisite for reaching the percent-level
accuracy targeted by the High-Luminosity LHC programme~\cite{Bruning:2025pmh}.
At the same time, the ML community has progressively shifted its focus from point
estimates to probabilistic predictions, based either on Bayesian
frameworks or on ensemble methods~\cite{MLgenUQ1,MLgenUQ2,MLgenU3}, and robust UQ is now
regarded as an essential ingredient of ML applications in
physics~\cite{Chen:2022pzc,Haussmann:2026gbi}.

The extraction of the parton distribution functions (PDFs) of the proton from
experimental data is a paradigmatic inverse problem of this
kind~\cite{DelDebbio:2026abr,Ubiali:2024pyg,Ball:2026dyb}.
Neural networks (NNs) have been employed in this context for more than twenty
years, since the first NN parametrisation of deep-inelastic scattering (DIS)
structure functions~\cite{Forte:2002fg}, which was followed by the NNPDF family of
global analyses, designed from the outset to deliver PDFs with faithful
uncertainties~\cite{DelDebbio:2007ee,Ball:2008by,NNPDF:2021njg}.
In order to test whether this goal is met, the NNPDF collaboration introduced
closure tests~\cite{NNPDF:2014otw,DelDebbio:2021whr,Barontini:2025lnl}: pseudo-data
are generated from a known underlying PDF, with fluctuations dictated by realistic
experimental uncertainties, and the resulting fit, including its uncertainty, is
compared with the known underlying PDF.
Closure tests are now a standard tool to study the statistical properties of PDF
uncertainties, and have been used, for instance, to scrutinise the Monte Carlo
replica method commonly adopted to propagate experimental errors to
PDFs~\cite{Costantini:2024wby,Costantini:2026sel}.
Because they are agnostic about the fitting methodology under scrutiny, closure tests
also offer a natural setting to benchmark different approaches to the same inverse
problem on an equal footing~\cite{Harland-Lang:2024kvt}.
This is greatly facilitated by recent open-source frameworks in which different
methodologies can be run with identical theory and data settings, such as
\texttt{colibri}~\cite{Costantini:2025agd}, the \texttt{NNPDF} code~\cite{NNPDF:2021uiq}
and \texttt{FPPDF}~\cite{Cruz-Martinez:2026rct}.

Gaussian processes (GPs)~\cite{books/lib/RasmussenW06} occupy a special place among
the methods available for this class of problems. Being Bayesian and
non-parametric, they yield full predictive distributions whose uncertainties can be
computed analytically, and for this reason they are often taken as a reference for
UQ. GPs have been successfully applied to inverse problems in several areas of
physics, ranging from geophysics~\cite{10.1093/gji/ggz520} to lattice
QCD~\cite{DelDebbio:2024lwm,Karpie:2019eiq,Horak:2021syv,Horak:2023xfb}, and have
recently been proposed for the determination of
PDFs~\cite{Candido:2024hjt,Medrano:2025cmg,Elmer:2026sbp}.
The key modelling choice in a GP is the kernel, which encodes the prior assumptions
on the smoothness, the correlations and the functional structure of the unknown
function.

In this paper we build on the exploratory study of Ref.~\cite{Candido:2024hjt} and
extend it to a fit of the full DIS dataset of Ref.~\cite{NNPDF:2021njg}.
The analysis is carried out within the \texttt{colibri}
framework~\cite{Costantini:2025agd}, whose \texttt{JAX}-based implementation
allows us to consider a significantly richer GP model than in the previous work: each of
the eight independent PDF combinations in the evolution basis, including a fitted charm
PDF, is described by an independent GP with a non-stationary kernel and a polynomial mean
function, for a total of 40 hyperparameters.
Theoretical constraints such as the momentum and valence sum rules and the kinematic limit
are imposed directly at the level of the GP, by conditioning on them as linear constraints,
positivity is included through its effect on the posterior of the hyperparameters, and the
hyperparameters are sampled by means of nested sampling.
We validate the methodology through closure tests over many independent realisations of the
pseudo-data, which allow us to assess the faithfulness of the GP uncertainties both in data
space and in PDF space. We then apply it to real DIS data at approximate N$^3$LO, including
the theory uncertainties due to missing and incomplete higher orders, and compare the results
with those obtained with the NNPDF methodology (\texttt{n3fit}), using exactly the same
theoretical and experimental inputs.

The paper is organised as follows.
In Sect.~\ref{sec:colibri} we briefly review the \texttt{colibri} framework.
In Sect.~\ref{sec:gp} we recall the basics of GP regression and formulate the
Bayesian inference problem for DIS data.
In Sect.~\ref{sec:model_constraints} we define our GP model and describe 
the implementation of theoretical constraints and of positivity, and the priors on the hyperparameters.
The methodology is validated by means of closure tests in Sect.~\ref{sec:closure},
while in Sect.~\ref{sec:realdata} we present the fit to real data and compare it with
analogous results from the {\tt n3fit} fitting methodology. 
We conclude in Sect.~\ref{sec:conclusions} and discuss possible future developments. 
Details on the numerical implementation of
the likelihood are given in App.~\ref{app:likelihood}.

%% file: colibri.tex
\begin{figure}[t]
    \centering
    \includegraphics[width=0.9\textwidth]{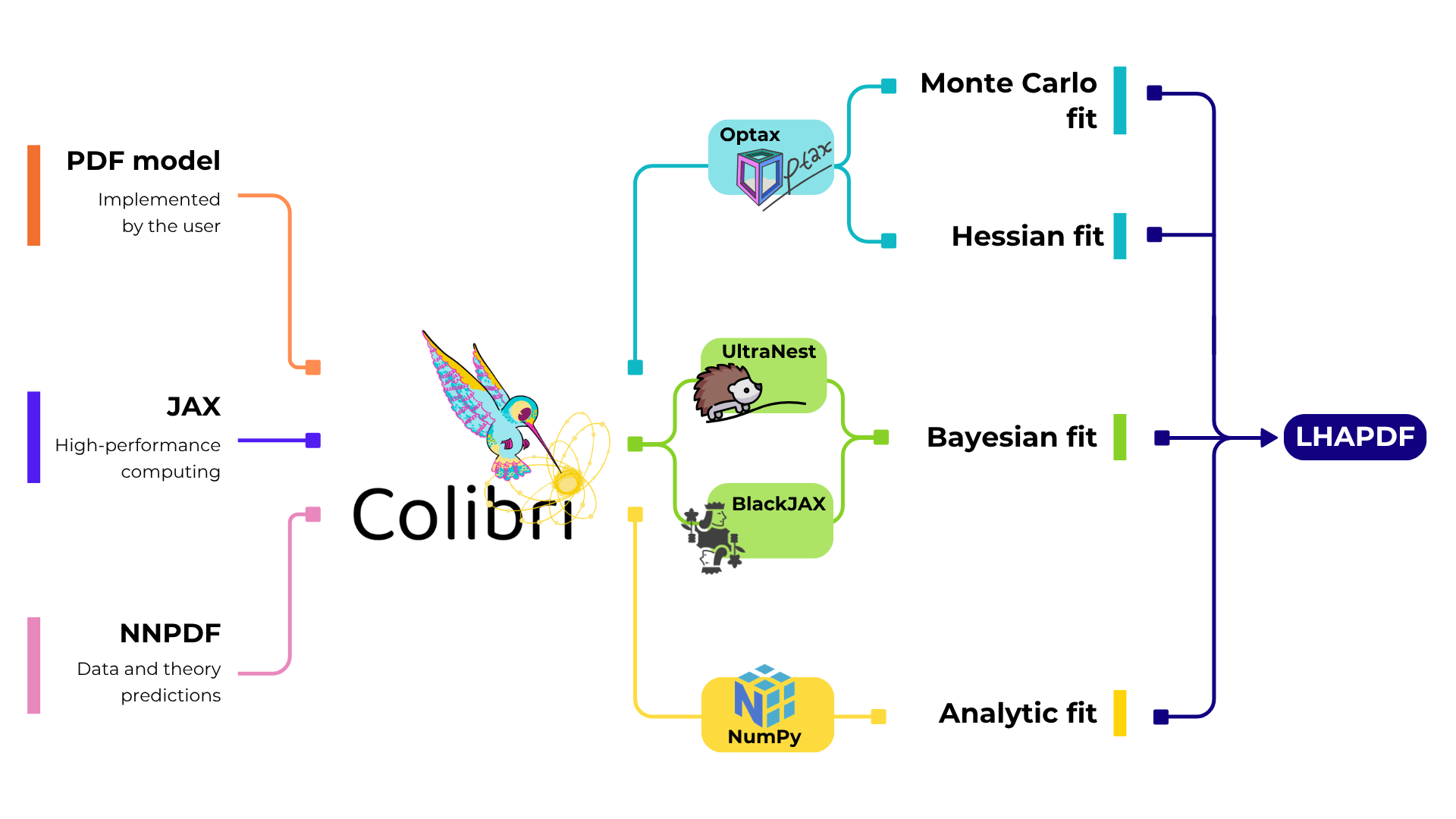}
    \caption{\sf Schematic structure of \texttt{colibri}, taken from
    Ref.~\cite{Costantini:2025agd}. The user provides the PDF model, while data and
    theoretical predictions are taken from the NNPDF framework and all numerical
    operations are performed in \texttt{JAX}. The same model can then be fitted
    with Monte Carlo replicas, with the Hessian method, or with Bayesian sampling. For linear models,
    the posterior can be computed analytically. The results are
    exported as \texttt{LHAPDF} grids.}
    \label{fig:colibri_diagram}
\end{figure}

All the results presented in this work are obtained with \texttt{colibri}~\cite{Costantini:2025agd},\footnote{The code is available at
\url{https://github.com/HEP-PBSP/colibri}, and the documentation at
\url{https://hep-pbsp.github.io/colibri}.}
an open-source \texttt{Python} framework for PDF determination designed to make it easy to
implement, test and compare different PDF parametrisations and inference strategies within
a common environment.
\texttt{colibri} is built on top of the NNPDF software infrastructure~\cite{NNPDF:2021uiq}:
experimental data, their covariance matrices and the theoretical predictions are taken from the
NNPDF framework, so that any methodology implemented in \texttt{colibri} can be run with
exactly the same data and theory settings used in NNPDF fits.
This feature is what allows us, in Sect.~\ref{sec:realdata}, to
compare the GP results with those of \texttt{n3fit} on an equal footing.
The numerical core of \texttt{colibri} is written in \texttt{JAX}~\cite{jax2018github}, which provides
just-in-time compilation, automatic differentiation and vectorisation, and makes it possible
to evaluate likelihoods involving large matrices efficiently, as required by the GP model
discussed in Sect.~\ref{sec:model_constraints}.
The overall structure of the code is summarised in Fig.~\ref{fig:colibri_diagram}.

\paragraph{Theoretical predictions.}
For DIS observables, theoretical predictions are computed by means of fast-kernel (FK)
tables~\cite{Barontini:2023vmr}, which combine partonic cross sections and DGLAP
evolution from the parametrisation scale $Q_0$ to the scale of the data into a single
linear map acting on the PDFs at $Q_0$, using a suitable interpolation grid in $x$ 
($x$-grid in the following).
The FK table of a given dataset is a tensor of shape
$(n_{\rm data}, n_{\rm fl}, n_x)$, where $n_{\rm fl}$ is the number of flavour
combinations entering the prediction for that dataset and $n_x$ is the number of points of
its $x$-grid. In general, different datasets depend on different subsets of flavours and
are defined on different subsets of a common grid of 50 points in $x$.
In order to write the GP inference problem in a compact matrix form, in \texttt{colibri}
each FK table is mapped onto the full flavour basis and onto the common $x$-grid by padding
the missing entries with zeros. FK tables of different datasets can then be concatenated
into a single matrix $\FKtab$ of shape $(\ndata, n_f\, n_x)$, and theoretical predictions
take the simple form
\begin{align}
  \label{eq:fk_convolution}
  \mathbf{y}^{\rm th} = \FKtab\, \mbf\,,
\end{align}
where $\mbf$ is the vector collecting the values of all fitted flavours on the common
$x$-grid, see Eq.~\eqref{eq:FunVect}.

\paragraph{PDF models and inference.}
\texttt{colibri} is organised around an abstract PDF model class: a specific methodology is
defined by a model object specifying its parameters and a function that, given a value
of the parameters, returns the PDFs on the $x$-grid, together with the corresponding
prior distribution. The framework then provides the likelihood of the data, the
interface to the samplers used to draw from the posterior distribution, and the routines
that export the results as \texttt{LHAPDF} grids~\cite{Buckley:2014ana}, 
ready to be used for any standard phenomenology applications.
The PDF models currently publicly available in \texttt{colibri}, together with instructions
on how to run a fit, are listed in the online documentation.
Four inference strategies are available for any given model, see
Fig.~\ref{fig:colibri_diagram}: a Monte Carlo replica fit, in which the model is
fitted to an ensemble of fluctuated pseudo-data replicas by gradient-based minimisation
with \texttt{Optax}~\cite{deepmind2020jax}; a Hessian fit, in which the $\chi^2$ is
minimised with \texttt{Optax} on the central data and the uncertainties are obtained from the
Hessian matrix at the minimum; a Bayesian fit, in which the posterior
distribution of the parameters is sampled either with the nested-sampling algorithm implemented
in \texttt{UltraNest}~\cite{Buchner:2021cql}, or with the \texttt{JAX}-native library
\texttt{BlackJAX}~\cite{Cabezas:2024blackjax}, which provides both nested sampling and
the No-U-Turn Sampler (NUTS)~\cite{Hoffman:2011ukg};
and, for models that are linear in their parameters, an analytic fit, in which the Gaussian posterior is
computed in closed form.
Since all these strategies share the same data, theory and model implementation,
differences in the results are due to the inference strategy alone.

\paragraph{The GP module.}
The GP methodology is implemented as a dedicated \texttt{colibri} module, in which the
generic building blocks of the framework are specialised to the GP case.
The GP module is not yet public, and will be released in a future version of the code.
The model class encodes the mean and kernel functions, introduced in
Eqs.~\eqref{eq:mean_colibri} and~\eqref{eq:gibbs_kernel_colibri} of Sect.~\ref{sec:model_constraints}, 
and a generic non-Gaussian prior can be defined over the hyperparameters $\theta$.
Since for DIS data the GP posterior on $\mbf$ is Gaussian for fixed $\theta$, the PDF
values can be integrated out analytically (see Sect.~\ref{sec:gp}), and the
Gaussian likelihood of the standard \texttt{colibri} implementation,
Eq.~\eqref{eq:likelihood_colibri}, is replaced by the marginal likelihood
$p(y|\theta)$ of Eq.~\eqref{eq:data_given_theta}, whose numerical implementation is
described in App.~\ref{app:likelihood}.
Samples of $\theta$ are drawn from $p(\theta|y)$ by nested sampling, using two independent
implementations: \texttt{UltraNest}~\cite{Buchner:2021cql}, natively interfaced to
\texttt{colibri}, and the \texttt{JAX}-native library \texttt{BlackJAX}~\cite{Cabezas:2024blackjax}.
Both samplers rely on the same implementation of the likelihood.
Results presented in the paper have been produced using \texttt{BlackJAX} running on GPUs and cross checked
with \texttt{UltraNest}.

%% file: gp.tex
In this Section we describe the Bayesian framework underlying our methodology.
Following the notation of Ref.~\cite{Candido:2024hjt}, we first recall the main
definitions of GP regression. We then formulate the inference problem for DIS data,
where the linearity of the theoretical predictions in the PDFs allows for a partly
analytical solution, and finally discuss how the posterior distribution of the PDFs
is computed in practice. The specific GP model used in this work is presented in
Sect.~\ref{sec:model_constraints}.

\subsection{GP recap and notation}
\label{sec:gp_recap}
We are interested in the determination of an unknown function
$f(x)$ with support $x\in [0,1]$.
The values of $f$ at any discrete set of points $\mathbf{x}=\{x_i; i=1,
\ldots, N\}$ define a vector of stochastic variables, which we refer to as parameters,
\begin{align}
    \label{eq:FunVect}
    \mathbf{f} = f(\mathbf{x}) =
    \begin{pmatrix}
        f_1 \\
        \vdots \\
        f_N
    \end{pmatrix} \in \mathbb{R}^N\,,
    \quad f_i = f(x_i)\,, \quad i=1,\ldots, N\, .
\end{align}
A GP is defined by the requirement that, for any choice of $\mathbf{x}$, the vector
$\mathbf{f}$ follows an $N$-dimensional Gaussian distribution,
\begin{align}
    \label{eq:FunMultiGauss}
    \mathbf{f} \sim \mathcal{N}(\mathbf{m},K)\, ,
\end{align}
whose mean and covariance are obtained by evaluating a mean function $m(x)$ and a
covariance function, or kernel, $k(x,x')$ on the grid,
\begin{align}
    \label{eq:FunMultiGaussDetails}
    \mathbf{m} &= m(\mathbf{x})\, , \quad
    K_{\mbx\mbx} = k(\mathbf{x},\mathbf{x}^T)\, ,
\end{align}
so that
\begin{align}
    \label{eq:MultiGaussAvgCov}
    E[f_i] &= m_i = m(x_i)\, , \\
    \mathrm{Cov}[f_i,f_j] &= (K_{\mbx\mbx})_{ij} = k(x_i,x_j)\, .
\end{align}
The mean and covariance functions define the prior model for $f$. They depend on a set
of hyperparameters $\theta$, which are themselves treated as stochastic variables with
prior distribution $p\left(\theta\right)$.
The joint prior distribution of parameters and hyperparameters is then
\begin{equation}
    \label{eq:prior_colibri}
    p\left( \mbf, \theta \right) = p\left( \mbf | \theta \right) p\left(\theta\right)
    \propto \frac{1}{\sqrt{\det K_{\mbx\mbx}}}
    \exp\left\{-\frac{1}{2}(\mathbf{f}-\mathbf{m})^T
    K_{\mbx\mbx}^{-1}
        (\mathbf{f}-\mathbf{m})\right\} p\left(\theta\right) \,,
\end{equation}
where both $\mathbf{m}$ and $K_{\mbx\mbx}$ depend on $\theta$.

In a PDF fit several independent functions, one for each fitted flavour combination,
have to be determined simultaneously. In this case $\mbf$ denotes the vector obtained
by stacking the vectors of Eq.~\eqref{eq:FunVect} for all flavours, evaluated on the
same grid $\mbx$, consistently with the structure of the FK tables discussed in
Sect.~\ref{sec:colibri}. Since in this work each flavour is described by an independent
GP (see Sect.~\ref{sec:model_constraints}), $\mathbf{m}$ is obtained by stacking the
mean vectors of the different flavours and $K_{\mbx\mbx}$ is block diagonal in flavour
space; correlations between flavours are induced only by the data and by the
theoretical constraints.

\subsection{The inference problem for DIS}
\label{sec:gp_inference}
Theoretical predictions for DIS structure functions are linear in the PDFs at the
parametrisation scale, see Eq.~\eqref{eq:fk_convolution}. The experimental data $y$
are modelled as
\begin{equation}
    \label{eq:DataWithErr}
    y = \FKtab \mathbf{f} + \mathbf{\epsilon}\,,
\end{equation}
where $\FKtab$ is the FK table and $\epsilon$ is a stochastic variable
representing the experimental uncertainty,
\begin{equation}
  \label{eq:EpsDistr}
  \mathbf{\epsilon} \sim \mathcal{N}\left(0, C_Y\right)\,,
\end{equation}
with $C_Y$ the experimental covariance matrix.
The likelihood of the data for given parameters is then
\begin{equation}
    \label{eq:likelihood_colibri}
    p\left( y |\mbf \right) \propto \exp\left\{-\frac{1}{2}(\FKtab \mathbf{f} - y)^T
    C_Y^{-1} (\FKtab \mathbf{f} - y)\right\} \,,
\end{equation}
which is the standard Gaussian likelihood implemented in \texttt{colibri}, and does not
depend on the hyperparameters.

We are interested in the joint posterior distribution of parameters and
hyperparameters,
\begin{equation}
    \label{eq:Numerical}
    p\left( \mbf, \theta |  y \right) \propto p\left( y |\mbf \right) p\left(\mbf, \theta \right) \,.
\end{equation}
In general, sampling Eq.~\eqref{eq:Numerical} requires exploring a very high-dimensional
space, since the number of parameters is $n_f\,n_x$. For DIS data, however, the problem
simplifies considerably. Combining Eqs.~\eqref{eq:prior_colibri}
and~\eqref{eq:likelihood_colibri}, the posterior can be written as
\begin{align}
  \label{eq:FullPosterior}
  p\left( \mbf, \theta |  y \right) =
  \frac{\exp\left\{-S(\mbf; \theta, y)\right\} p\left( \theta \right)}{\int d\theta\, d\mbf\,  \exp\left\{-S(\mbf; \theta, y)\right\}
  p\left(\theta\right) }\,,
\end{align}
with
\begin{align}
    \label{eq:LogLossIntroduced}
    S(\mbf; \theta, y) & =
      \frac12 \left\{
        (\mathbf{f}-\mathbf{m})^T
        K_{\mbx\mbx}^{-1}
            (\mathbf{f}-\mathbf{m}) +
            (\FKtab \mathbf{f} - y)^T
            C_Y^{-1} (\FKtab \mathbf{f} - y)
      \right\} \nonumber \\
      & + \frac12 \log\det\left(2\pi K_{\mbx\mbx}\right)
      + \frac12 \log\det\left(2\pi C_Y\right)\,,
\end{align}
where we have included the normalisation factors of the prior and of the likelihood.
Introducing the marginal likelihood, or evidence, for fixed hyperparameters,
\begin{align}
\label{eq:marglikelihood}
  p\left(y|\theta\right) = \int d\mbf\, p\left( y |\mbf \right) p\left( \mbf | \theta \right)
  = \int d\mbf\,  \exp\left\{-S(\mbf; \theta, y)\right\}\,,
\end{align}
Eq.~\eqref{eq:FullPosterior} can be factorised as
\begin{align}
    \label{eq:posterior_factorised}
    p\left( \mbf, \theta |  y \right) =
    p\left( \mbf| \theta, y \right) p\left( \theta | y \right)\,,
\end{align}
with
\begin{align}
  \label{eq:posterior_factors}
  p\left(\mbf| \theta,y\right) = \frac{\exp\left\{-S(\mbf; \theta, y)\right\}}
  {p\left(y|\theta\right)} \quad \text{and} \quad
  p\left(\theta | y \right) =
  \frac{p\left(y|\theta\right) p\left(\theta\right)}
   {\int d\theta\, p\left(y|\theta\right)
   p\left(\theta\right)}\,.
\end{align}
Since $S$ is quadratic in $\mbf$, both factors can be computed in closed form.
The posterior of the parameters for fixed hyperparameters is again Gaussian,
\begin{equation}
    \label{eq:PostDataGauss}
    p\left(\mbf| \theta,y\right)
    = \mathcal{N}\left(\mbf; \mathbf{\tilde m}, \tilde{K}_{\mbx\mbx}\right)\,,
\end{equation}
with mean and covariance given by
\begin{align}
    \label{eq:MeanPostData}
    \mathbf{\tilde m}
      &= \mathbf{m} + K_{\mbx\mbx} \FKtabT\,
      \covthdat^{-1}\,
      \left(\mathbf{y} - \FKtab \mathbf{m}\right)\, ,\\
    \label{eq:CovPostDataBis}
    \tilde{K}_{\mbx\mbx}
      &= K_{\mbx\mbx} -
      K_{\mbx\mbx} \FKtabT
      \covthdat^{-1}\,
      \FKtab K_{\mbx\mbx}\,,
\end{align}
where
\begin{equation}
  \label{eq:covthdatDef}
  \covthdat = \FKtab K_{\mbx\mbx} \FKtabT + C_Y\,
\end{equation}
is the sum of the experimental covariance matrix and of the prior PDF covariance
propagated to data space. Note that $\covthdat$ is always invertible, since $C_Y$ is
positive definite.
The marginal likelihood is a Gaussian distribution in data space,
\begin{align}
    \label{eq:data_given_theta}
      p\left(y | \theta\right) =
       \frac{1}
       {\sqrt{\det \left[2\pi \covthdat\right]}}\,
       \exp\left\{-\frac{1}{2}\,\left(y-\FKtab \mbm \right)^T\covthdat^{-1}\left(y-\FKtab \mbm\right)\right\}\,,
\end{align}
which depends on the hyperparameters through $\mbm$ and $K_{\mbx\mbx}$. The term in
the exponent rewards hyperparameters for which the prior mean provides a good description of
the data, while the determinant penalises overly flexible models, thus providing an
automatic Occam razor~\cite{books/lib/RasmussenW06}.
In practice, the inference problem in the full space of parameters and hyperparameters
reduces to the sampling of the hyperparameter posterior,
\begin{align}
    \label{eq:inferenceDIS}
    p\left(  \theta |  y \right) \propto p\left( y |\theta \right) p\left(\theta \right)\,,
\end{align}
whose dimension is given by the number of hyperparameters (40 in our model, see
Sect.~\ref{sec:model_constraints}), while the dependence on the parameters $\mbf$ is
treated analytically.
The numerically stable evaluation of Eq.~\eqref{eq:data_given_theta} is described in
App.~\ref{app:likelihood}.

\subsection{PDF posterior and uncertainties}
\label{sec:gp_posterior}
The mean and covariance of the PDFs (and, in the same way, of any observable 
that is a function of the PDFs) are given by expectation values over the posterior
$p\left( \mbf, \theta |  y \right)$. Using Eq.~\eqref{eq:posterior_factorised}, the
integral over the parameters can be performed analytically, and we obtain
\begin{align}
    \label{eq:mc_mean}
    \langle \mbf \rangle = \int d\theta \int d \mbf \, \mbf \,  p\left( \mbf, \theta |  y \right) =
    \int d\theta \left[\int d \mbf \, \mbf \, p\left( \mbf| \theta, y \right) \right]p\left( \theta | y \right)
    = \int d\theta \, \mathbf{\tilde m}\left(\theta\right) p\left( \theta | y \right)\,,
\end{align}
and, by the same argument,
\begin{align}
    \mathrm{Cov}\left[\mbf\right] & = \int d\theta \int d \mbf  \,  p\left( \mbf, \theta |  y \right)
      \left(\mbf - \langle \mbf \rangle\right)\left(\mbf - \langle \mbf \rangle\right)^T  \nonumber \\
      \label{eq:mc_error_decomposed}
      & = \int d\theta \,
      \left[\tilde{K}_{\mbx\mbx}\left(\theta \right) + \left(\mathbf{\tilde m}\left(\theta\right) -\langle \mbf \rangle \right)
      \left(\mathbf{\tilde m}\left(\theta\right) -\langle \mbf \rangle \right)^T\right] p\left(\theta |  y \right)\,.
\end{align}
As noted, for example, in Ref.~\cite{Medrano:2025cmg}, Eq.~\eqref{eq:mc_error_decomposed} expresses the PDF uncertainty as the sum of two
contributions: the first is the average of the GP posterior covariance, i.e.\ the
uncertainty for fixed hyperparameters, which accounts for the finite precision of the
data; the second is the spread of the posterior mean as the hyperparameters vary, which
accounts for the uncertainty on the prior model itself.

The integrals over $\theta$ in Eqs.~\eqref{eq:mc_mean} and~\eqref{eq:mc_error_decomposed}
can be computed by Monte Carlo integration, using a set of samples $\{\theta_n\}_{n=1}^{N_\theta}$
drawn from $p\left(\theta|y\right)$,
\begin{align}
    \label{eq:mc_estimates}
    \langle \mbf \rangle \simeq \frac{1}{N_\theta}\sum_{n=1}^{N_\theta} \mathbf{\tilde m}\left(\theta_n\right)\,,
    \qquad
    \mathrm{Cov}\left[\mbf\right] \simeq \frac{1}{N_\theta}\sum_{n=1}^{N_\theta}
    \left[\tilde{K}_{\mbx\mbx}\left(\theta_n \right) + \left(\mathbf{\tilde m}\left(\theta_n\right) -\langle \mbf \rangle \right)
      \left(\mathbf{\tilde m}\left(\theta_n\right) -\langle \mbf \rangle \right)^T\right]\,.
\end{align}
The samples can be generated either with MCMC or nested-sampling algorithms, which
produce (possibly weighted) samples from $p\left(\theta|y\right)$ using the analytical
expression of the likelihood Eq.~\eqref{eq:data_given_theta}, or with importance
sampling.
In this work we use nested sampling, as described in Sect.~\ref{sec:colibri}, and resample its
weighted output to $N_\theta = 100$ equally weighted samples, to which
Eq.~\eqref{eq:mc_estimates} applies directly; in general, for weighted samples,
Eq.~\eqref{eq:mc_estimates} is replaced by the corresponding weighted averages.
The final PDF posterior, made of $N_{\rm rep}$ PDF replicas, can be produced in two ways.
For each of the $N_\theta$ samples $\theta_n$,
$N^{\theta}_{\rm rep}$ Gaussian samples of $\mbf$ can be generated
using Eqs.~\eqref{eq:MeanPostData},~\eqref{eq:CovPostDataBis},
for a total of $N_{\rm rep} = N_{\theta}\times N^{\theta}_{\rm rep}$ PDF replicas.
This was the approach followed in Ref.~\cite{Candido:2024hjt}.
The replicas obtained in this way sample exactly the PDF posterior, which is a mixture of Gaussians,
up to the finite number of hyperparameter samples $N_\theta$.
Alternatively, we can compute the averages in Eq.~\eqref{eq:mc_estimates} from an ensemble of hyperparameters, 
and then generate $N_{\rm rep}$ replicas of the PDFs from a multivariate Gaussian distribution with the mean and covariance 
given by these averages.
This definition has the same mean and covariance as the mixture, 
but neglects the higher moments,
so that the two methods give the same PDF central values and standard deviations, and can differ only in the shape of the
distribution.
We choose the first approach as our default,
using $N_{\rm rep} = 1000$, $N_{\theta}=100$ and $N^{\theta}_{\rm rep}=10$.
The final PDF replicas are then evolved and stored in
\texttt{LHAPDF} format, so that they can be used with the same tools as any other Monte
Carlo PDF set.

We note in passing that Eqs.~\eqref{eq:mc_mean} and~\eqref{eq:mc_error_decomposed} have a
more general validity: they have been used for instance in Ref.~\cite{Cruz-Martinez:2026aqe}, 
to combine PDF fits obtained with different choices of the hyperparameters 
of the NNPDF methodology, and to quantify the corresponding increase in PDF uncertainty.

\subsection{Theory covariance matrix and multiplicative uncertainties}
\label{sec:theory_cov}
When theory uncertainties are included, as in the fits to real data of Sect.~\ref{sec:realdata},
the theory covariance matrix accounting for missing higher-order uncertainties
(MHOU)~\cite{NNPDF:2019vjt,NNPDF:2019ubu} and, at aN3LO, for incomplete higher-order
uncertainties (IHOU)~\cite{NNPDF:2024nan}, is added to the experimental one, $C_Y \to C_Y + C_{\rm th}$.
Multiplicative uncertainties, such as normalisation uncertainties, lead to a biased
estimate of the PDFs if the covariance matrix $C_Y$ is constructed by rescaling them with
the experimental central values. As in NNPDF fits~\cite{NNPDF:2021njg}, 
we use the $t_0$ prescription of Ref.~\cite{Ball:2009qv}, in which multiplicative uncertainties are
rescaled by theoretical predictions computed with a fixed PDF set, $t_0$, rather than by
the data. 
The hyperparameter samples $\{\theta_n\}$ are generated with the covariance matrix built
from an external $t_0$ PDF (NNPDF4.0) in fits to real data, 
and with the experimental covariance matrix in closure tests.
Then, keeping the samples $\{\theta_n\}$ fixed, the covariance matrix is iterated:
the mean PDF of Eq.~\eqref{eq:mc_mean}, computed with the current covariance matrix,
is used as $t_0$ PDF to build a new $C_Y$, and the procedure is repeated.
We perform two iterations, and the resulting covariance matrix $C_Y^{(t_0)}$ is used 
to compute the mean and covariance of Eqs.~\eqref{eq:mc_mean},~\eqref{eq:mc_error_decomposed} 
from which the replicas are generated.
For ease of notation we will keep denoting $C_Y^{(t_0)}$ as $C_Y$.
The rows of the theory constraints (Sect.~\ref{sec:sumrules}) and, when present, 
the theory covariance matrix do not depend on the $t_0$ PDF and are not modified by the iterations.
The hyperparameters are not re-inferred with the iterated covariance matrix:
this would require repeating the sampling at each iteration, and we have verified that 
final results remain essentially unaffected when doing so.

%% file: model.tex
In this Section we define our GP model, i.e.\ the mean and covariance functions
implemented in \texttt{colibri} and the corresponding hyperparameters.
We then describe how theoretical constraints, in particular the valence and
momentum sum rules and the kinematic limit at $x=1$, are imposed, and finally
discuss the prior distribution of the hyperparameters and the implementation of positivity.

\subsection{Model}
\label{sec:model}
We work in the evolution basis.  
Writing $q^\pm = q \pm \bar q$, the flavours of the evolution basis are defined as
\begin{align}
    \label{eq:evol_basis_def}
    \Sigma &= u^+ + d^+ + s^+ + c^+ + b^+ + t^+\,, & V &= u^- + d^- + s^- + c^- + b^- + t^-\,, \nonumber\\
    T_3 &= u^+ - d^+\,, & V_3 &= u^- - d^-\,, \nonumber\\
    T_8 &= u^+ + d^+ - 2 s^+\,, & V_8 &= u^- + d^- - 2 s^-\,, \nonumber\\
    T_{15} &= u^+ + d^+ + s^+ - 3 c^+\,, & V_{15} &= u^- + d^- + s^- - 3 c^-\,, \nonumber\\
    T_{24} &= u^+ + d^+ + s^+ + c^+ - 4 b^+\,, & V_{24} &= u^- + d^- + s^- + c^- - 4 b^-\,, \nonumber\\
    T_{35} &= u^+ + d^+ + s^+ + c^+ + b^+ - 5 t^+\,, & V_{35} &= u^- + d^- + s^- + c^- + b^- - 5 t^-\,,
\end{align}
together with the gluon $g$.
In the fits presented in this work charm is fitted: 
the fitting scale $Q_0 = 1.65$~GeV lies above
the charm threshold $m_c = 1.51$~GeV and we parametrise 8 independent flavours
\begin{align}
    \label{eq:evol_basis}
    f_a = \{\Sigma, g, V, V_3, V_8, T_3, T_8, T_{15}\}\,.
\end{align}
The bottom and top quarks vanish at $Q_0$, so that
$V_{24} = V_{35} = V$ and $T_{24} = T_{35} = \Sigma$.
We assume a symmetric charm, $c = \bar c$, i.e.\ $c^- = 0$, so that $V_{15} = V$ is not fitted.
The quantities which are fitted are the momentum distributions $x f_a(x)$ on a grid of 50 points,
given by the union of the $x$-grids of the FK tables and ranging from $x = 2\cdot 10^{-7}$ to $x=1$.
Each flavour is modelled by an independent GP, which describes the momentum distribution
$x f_a(x)$ with mean function $m^{(a)}(x)$ and kernel $k^{(a)}(x,y)$.
We use a polynomial mean function and a variation of the Gibbs kernel~\cite[p.~93]{books/lib/RasmussenW06},
previously used in Ref.~\cite{Candido:2024hjt}
\begin{align}
    \label{eq:mean_colibri}
    &m^{(a)}\left(x\right) = x^{\theta^{(a)}}\left(1-x\right)^{\gamma^{(a)}} \\
    \label{eq:gibbs_kernel_colibri}
    &k^{(a)}\left(x,y\right) = x^{\alpha^{(a)}}y^{\alpha^{(a)}}\left(\sigma^{(a)}\right)^2
    \sqrt{\frac{2\, l^{(a)}\left(x\right)l^{(a)}\left(y\right)}{\left[l^{(a)}\left(x\right)\right]^2
    + \left[l^{(a)}\left(y\right)\right]^2}}
    \exp\left[-\frac{\left(x-y\right)^2}{\left[l^{(a)}\left(x\right)\right]^2 + \left[l^{(a)}\left(y\right)\right]^2}\right]\,
\end{align}
with an $x$-dependent correlation length
\begin{align}
    l^{(a)}\left(x\right) = l_0^{(a)} \times \left(x + \delta\right)\,.
\end{align}
The quantities $\sigma^{(a)}\,, \alpha^{(a)}\,, \theta^{(a)}\,, \gamma^{(a)}\,, l_0^{(a)}$ are the hyperparameters
of the GP describing flavour $a$,
while $\delta = 10^{-6}$ is a small fixed number, common to all flavours, which regularises $k^{(a)}$
when $x,y \rightarrow 0$. 
The model therefore has $8 \times 5 = 40$ hyperparameters.
In the following, when no confusion can arise, we drop the flavour index and write
simply $\sigma$, $\alpha$, $\theta$, $\gamma$ and $l_0$.
The different ingredients of the model have a simple interpretation.
The mean function reproduces the power-like behaviour of PDFs at small and large $x$
expected on general grounds, and commonly used in parametric
fits~\cite{Bailey:2020ooq,Hou:2019efy}.
The kernel is non-stationary: the factor $x^{\alpha}y^{\alpha}$ controls how the size of the
fluctuations around the mean scales at small $x$, while the correlation length grows
linearly with $x$. For $\delta \ll x \ll 1$ the correlation length is approximately constant in $\log x$, reflecting the fact that the small-$x$ region is
naturally described in logarithmic variables, while at large $x$ it becomes of order
$l_0$, and the PDFs are smooth on the scale of $x$.
The overall variance $\sigma^2$ sets the size of the deviations from the mean
function allowed by the prior.

\subsection{Hyperparameter priors}
\label{sec:hyperparameter_priors}
The priors on the hyperparameters of Eqs.~\eqref{eq:mean_colibri},~\eqref{eq:gibbs_kernel_colibri}
are independent for each hyperparameter and each flavour, and are summarised in Table~\ref{tab:hyperparameter_priors}.
For $\sigma$, $\alpha$, $\theta$ and $\gamma$ we use uniform priors,
whose ranges encode the expected behaviour of each flavour.
The large-$x$ exponent of the mean is $1\le\gamma\le 10$ for all flavours, so that the mean vanishes as $x\to 1$.
For $\Sigma$ and $T_{15}$ the small-$x$ exponents of the mean and of the kernel are negative,
$-0.5 \le \theta,\,\alpha \le -0.01$, so that both the PDF and its uncertainty can grow at small $x$,
and the uncertainty does not shrink to zero below the data;
for the gluon $-0.5\le\theta,\,\alpha\le 0.5$, allowing for a mean and an uncertainty which
grow, are flat or decrease at small $x$.
For the non-singlet flavours $xV$, $xV_3$, $xV_8$, $xT_3$, $xT_8$, which are expected to vanish at small $x$,
the exponents are positive.
The amplitude $\sigma$, which together with $x^{\alpha}$ sets the size of the prior fluctuations of $xf_a$ around the mean,
has an upper bound chosen large enough to accommodate the expected size of each flavour.
For the length scale $l_0$ we use instead a half-Cauchy prior,
$p(l_0) \propto \left[1 + \left(l_0 - l_{\rm min}\right)^2/s^2\right]^{-1}$ for $l_0 \ge l_{\rm min}$,
with $l_{\rm min} = 0.6$ and $s = 1$ for all flavours:
since $l(x) = l_0\,(x + \delta)$, $l_0$ is the correlation length in units of $x$,
and the lower bound excludes correlation lengths much shorter than $x$ itself,
which would allow for unphysical oscillations of the PDFs,
while the heavy tail leaves the data free to select smoother functions.
The same priors are used in all the fits presented in this work, both in closure tests and on real data.
\begin{table}
    \centering
    \small
    \begin{tabular}{lccccc}
        \toprule
        Flavour & $l_0$ & $\sigma$ & $\alpha$ & $\theta$ & $\gamma$ \\
        \midrule
        $\Sigma$ & HC$(0.6, 1)$ & $[0, 2]$ & $[-0.5, -0.01]$ & $[-0.5, -0.01]$ & $[1, 10]$ \\
        $g$ & HC$(0.6, 1)$ & $[0, 10]$ & $[-0.5, 0.5]$ & $[-0.5, 0.5]$ & $[1, 10]$ \\
        $V$ & HC$(0.6, 1)$ & $[0, 10]$ & $[0, 1]$ & $[0, 10]$ & $[1, 10]$ \\
        $V_3$ & HC$(0.6, 1)$ & $[0, 5]$ & $[0, 4]$ & $[0, 10]$ & $[1, 10]$ \\
        $V_8$ & HC$(0.6, 1)$ & $[0, 5]$ & $[0, 1]$ & $[0, 10]$ & $[1, 10]$ \\
        $T_3$ & HC$(0.6, 1)$ & $[0, 4]$ & $[0, 4]$ & $[0, 10]$ & $[1, 10]$ \\
        $T_8$ & HC$(0.6, 1)$ & $[0, 5]$ & $[0, 1]$ & $[0, 10]$ & $[1, 10]$ \\
        $T_{15}$ & HC$(0.6, 1)$ & $[0, 4]$ & $[-0.5, -0.01]$ & $[-0.5, -0.01]$ & $[1, 10]$ \\
        \bottomrule
    \end{tabular}
    \caption{\sf Priors on the hyperparameters of each fitted flavour.
    $[a, b]$ denotes a uniform prior in the interval $[a,b]$,
    HC$(l_{\rm min}, s)$ a half-Cauchy prior with lower bound $l_{\rm min}$ and scale $s$.}
    \label{tab:hyperparameter_priors}
\end{table}

\subsection{Sum rules and kinematic limit}
\label{sec:sumrules}
PDFs should satisfy the momentum and valence sum rules, given at $Q_0$ by
\begin{align}
    \label{eq:momentum_sr}
    \int_0^1 dx\, x \left(g\left(x,Q_0\right) + \Sigma\left(x,Q_0\right)\right) = 1
\end{align}
and
\begin{align}
    \label{eq:valence_sr}
    \int_0^1 dx\, V \left(x,Q_0\right) = \int_0^1 dx\, V_8 \left(x,Q_0\right)  = 3\,, \quad
    \int_0^1 dx\, V_3 \left(x,Q_0\right) = 1\,.
\end{align}
The integrals are computed with the trapezoidal rule in $\ln x$, 
\begin{align}
    \label{eq:num_integral_smr}
    \int_0^1 dx\, f_a\left(x\right) &= \int d\ln x\, \left(x f_a\right) \simeq \sum_{i=1}^{N-1}\left[(xf_a)_i + (xf_a)_{i+1}\right]\frac{\ln x_{i+1}-\ln x_i}{2}\,, \nonumber\\
    \int_0^1 dx\, x f_a\left(x\right) &= \int d\ln x\, x \left(x f_a\right) \simeq \sum_{i=1}^{N-1}\left[x_i (xf_a)_i + x_{i+1}(xf_a)_{i+1}\right]\frac{\ln x_{i+1}-\ln x_i}{2}\,,
\end{align}
where $(xf_a)_i$ is the value of $x f_a$ at the grid point $x_i$ and the region below the first grid point
$x_1 = 2\cdot10^{-7}$ is neglected.
The sum rules are therefore linear functions of the fitted variables, $\mathcal{A}\,\mbf$,
and can be imposed as additional ``data points'', just as if they were
experimental data, by conditioning on
\begin{align}
    \label{eq:sr_constraint}
    \mathcal{A}\, \mbf = \mathbf{v} + \epsilon_{\mathbf v}\,, \qquad \epsilon_{\mathbf v} \sim \mathcal{N}\left(0, {\rm diag}\left(\sigma_{\mathbf v}^2\right)\right)\,,
\end{align}
with $\mathbf{v} = (1, 3, 1, 3)$ the values of the momentum, 
$V$, $V_3$ and $V_8$ sum rules, and
$\sigma_{\mathbf v}$ a tolerance accounting for their numerical computation.
In practice the rows of $\mathcal{A}$ are appended to the FK table $\FKtab$, 
the values $\mathbf{v}$ to the data $y$, and $\sigma^2_{\mathbf v}$ 
to the diagonal of the covariance matrix $C_y$, which is extended block-diagonally,
so that the sum rules enter Eqs.~\eqref{eq:MeanPostData},~\eqref{eq:CovPostDataBis} and the
marginal likelihood exactly as the data.
We use $\sigma_{\mathbf v} = 10^{-3}$ for the momentum and $V_3$ sum rules, 
and $10^{-2}$ for the $V$ and $V_8$ ones.
We have verified that the numerical integration reproduces the integrals 
of existing PDF sets well.

In the same way we impose the kinematic limit $x f_a(x=1) = 0$ for each fitted flavour,
by conditioning on the value of $x f_a$ at the last grid point $x_N = 1$ 
being zero within $\sigma = 10^{-3}$.
This gives 8 additional constraints, one for each flavour of Eq.~\eqref{eq:evol_basis}.
The rows of the extended FK table are ordered as data, kinematic limit and sum rules.

\subsection{Positivity}
\label{sec:positivity}
Following Ref.~\cite{NNPDF:2021njg}, we require the positivity of a set of pseudo-observables
evaluated at $Q^2_{\rm POS}=5$~GeV$^2$: the DIS structure functions $F_2^u$, $F_2^d$, $F_2^s$, $F_L$ and $F_2^c$,
and the $\overline{\rm MS}$ PDFs $u$, $\bar u$, $d$, $\bar d$, $s$, $\bar s$ and $g$.
We restrict to these DIS-like observables, which are linear in the fitted PDFs,
\begin{align}
    \label{eq:positivity_obs}
    \mathbf z = \FKtab^{\rm POS}\,\mbf\,,
\end{align}
with $\FKtab^{\rm POS}$ the corresponding FK table on the fit grid,
and the index $\alpha$ of $z_\alpha$ labelling observables and kinematic points;
the Drell--Yan positivity observables of Ref.~\cite{NNPDF:2021njg} are not included.

For fixed $\theta$ and $y$, $\mathbf z$ is Gaussian under the posterior of Eq.~\eqref{eq:PostDataGauss},
with mean and covariance
\begin{align}
    \label{eq:positivity_moments}
    \boldsymbol\mu = \FKtab^{\rm POS}\,\mathbf{\tilde m}\,,\qquad
    S = \FKtab^{\rm POS}\,\tilde K_{\mbx\mbx}\,\FKtab^{{\rm POS}\,T}\,,
\end{align}
so that the probability that all the positivity observables are simultaneously positive is
\begin{align}
    \label{eq:positivity_prob}
    P\left(\mathbf{z}\geq0\,|\,y,\theta\right) = \int d\mathbf z \,\mathcal{N}\left(\mathbf z; \boldsymbol\mu, S\right)\, \Theta\left[\mathbf z\geq0\right]\,.
\end{align}
By multiplying this quantity by the marginal likelihood,
we obtain the evidence for the data together with the observation that the positivity observables are non-negative, given by
\begin{align}
    \label{eq:positivity_evidence}
    p\left(y,\,\mathbf z\geq0\,|\,\theta\right) = P\left(\mathbf{z}\geq0\,|\,y,\theta\right) p\left(y|\,\theta\right)\,,
\end{align}
which can be used in place of the marginal likelihood of Eq.~\eqref{eq:data_given_theta} 
to generate samples from
\begin{align}
    \label{eq:inferenceDISPOS}
    p\left(  \theta |  y,\,\mathbf{z}\geq0 \right) \propto p\left( y,\,\mathbf{z}\geq0 |\theta \right) p\left(\theta \right)\,.
\end{align}
Positivity is thus treated as additional information on the hyperparameters, on the same footing as the data.
The exact numerical implementation of Eq.~\eqref{eq:inferenceDISPOS} would require the computation of 
the integral of Eq.~\eqref{eq:positivity_prob} for each likelihood call.
To avoid such complication we instead consider the probability of each $z_{\alpha}$ being positive
\begin{align}
    \label{eq:positivity_prob_single}
    P\left(z_\alpha\geq0\,|\,y,\theta\right) = \Phi\left(t_\alpha\right)\,,\qquad t_\alpha = \frac{\mu_\alpha}{s_\alpha}\,,\qquad s^2_\alpha = S_{\alpha\alpha}\,,
\end{align}
with $\Phi$ the standard normal cumulative distribution.
The marginal likelihood of Eq.~\eqref{eq:data_given_theta} is then replaced by
\begin{align}
    \label{eq:positivity_penalty}
    \log p\left(y|\theta\right) \;\to\; \log p\left(y|\theta\right) + \lambda \sum_\alpha \log\Phi\left(t_\alpha\right)\,.
\end{align}
For $\lambda=1$ and uncorrelated positivity observables
$\prod_\alpha\Phi(t_\alpha) = P\left(\mathbf{z}\geq0\,|\,y,\theta\right)$, and Eq.~\eqref{eq:inferenceDISPOS}
is recovered exactly. In general the two differ, since the observables are correlated through the kernel and the data.
Computing Eq.~\eqref{eq:positivity_prob} numerically for a few posterior samples of our fits, we find that
$\sum_\alpha\log\Phi(t_\alpha)$ is larger in absolute value than $\log P\left(\mathbf{z}\geq0\,|\,y,\theta\right)$ by about 30--40\%,
i.e.\ with $\lambda=1$ the penalty somewhat overweights positivity.

The penalty $-\log\Phi(t_\alpha)$ is exponentially small for $t_\alpha\gg1$, equal to $\log2$ for $\mu_\alpha=0$
independently of $s_\alpha$, and, for a posterior mean negative by several standard deviations, $t_\alpha\ll-1$,
grows as $t_\alpha^2/2$, as the $\chi^2$ of a data point $z_\alpha=0$ with uncertainty $s_\alpha$.
A violation of positivity can therefore be reduced either by moving the mean or by enlarging the uncertainty $s_\alpha$, i.e.\ by
choosing more flexible hyperparameters; the latter is limited by the determinant term of the marginal likelihood,
Eq.~\eqref{eq:data_given_theta}, which penalises overly flexible models, and by the data, which constrain the
uncertainty where they are precise.
Note that the penalty acts only on the hyperparameters: for fixed $\theta$ the PDFs still follow the Gaussian of
Eq.~\eqref{eq:PostDataGauss}, and individual replicas can violate positivity. 
In this work we will use Eq.~\eqref{eq:positivity_penalty}, 
and defer the study of alternative options to future studies.

%% file: results_ct.tex
In this Section we validate the new methodology using closure tests.
We rely on a DIS-only dataset (see Tab.~2.1 of Ref.~\cite{NNPDF:2021njg}), and
we use the model with fitted charm described in Sect.~\ref{sec:model_constraints}, with
$Q_0 = 1.65$~GeV, 8 fitted flavours and the priors of Table~\ref{tab:hyperparameter_priors}.
Samples of the hyperparameters are obtained with nested sampling (BlackJAX, 500 live points), 
keeping 100 posterior samples.
Using the terminology of Ref.~\cite{DelDebbio:2021whr}, we consider level-1 pseudo-data
\begin{align}
    \label{eq:level1_data}
y^{(l)} = T^{\rm L0} + \eta^{(l)}\,,
\end{align}
where $T^{\rm L0} = \FKtab \mbf^{\rm true}$ are the level-0 predictions
of the underlying law, $\eta^{(l)} \sim \mathcal{N}(0, C_Y)$ is the level-1 noise
and $l$ labels different instances of the noise,
using as underlying laws the NNPDF4.0~\cite{NNPDF:2021njg} and MSHT20~\cite{Bailey:2020ooq} NNLO sets.
Since the GP methodology is Bayesian, the posterior is computed directly from each set of level-1 pseudo-data,
without generating Monte Carlo replicas of the data as in a level-2 closure test.

\subsection{Posterior distributions for a single closure test}
\label{sec:ct_posteriors}
\begin{figure}
    \centering
    \includegraphics[scale=0.61]{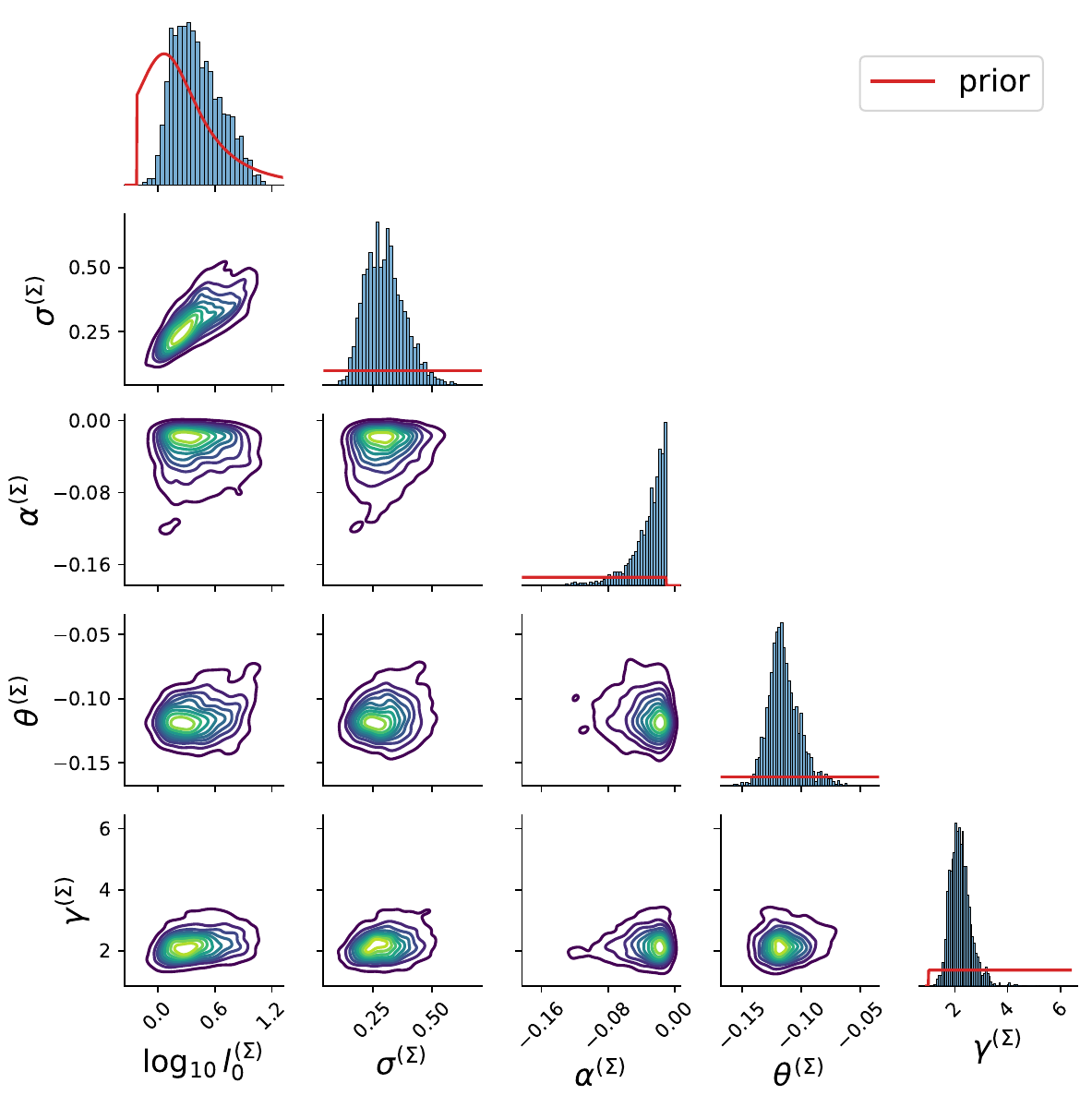} 
    \includegraphics[scale=0.4]{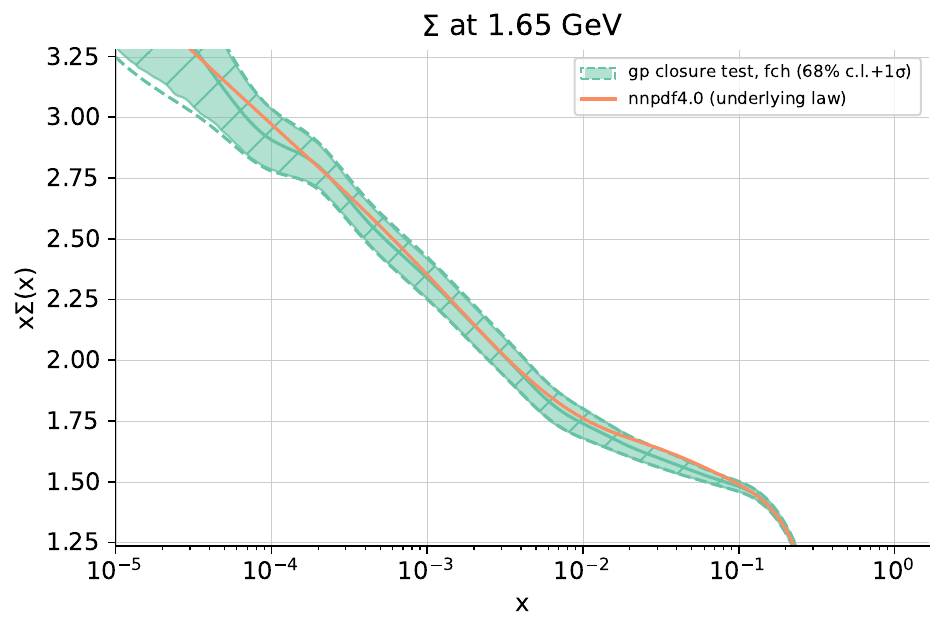} 
    \includegraphics[scale=0.4]{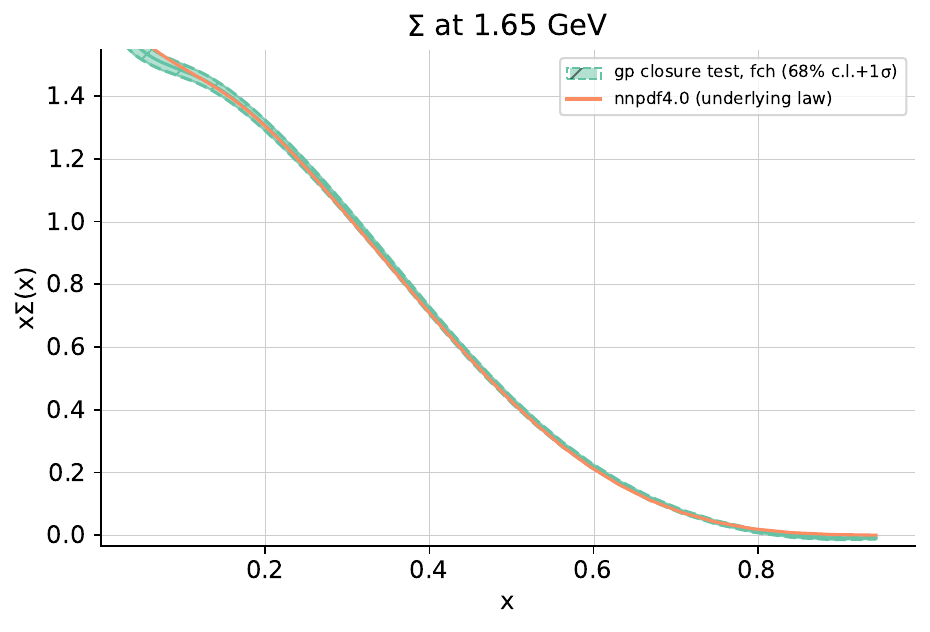} 
    \caption{\sf Closure test with NNPDF4.0 as underlying law, for a single set of level-1
    pseudo-data. Top: posterior distributions of the singlet hyperparameters, with the prior
    shown in red. Bottom: singlet PDF at $Q_0=1.65$~GeV on a logarithmic (left) and linear
    (right) scale in $x$, compared with the underlying law; the band is the 68\% c.l.\ interval.}
    \label{fig:posterior_sigma}
\end{figure}

\begin{figure}
    \centering
    \includegraphics[scale=0.62]{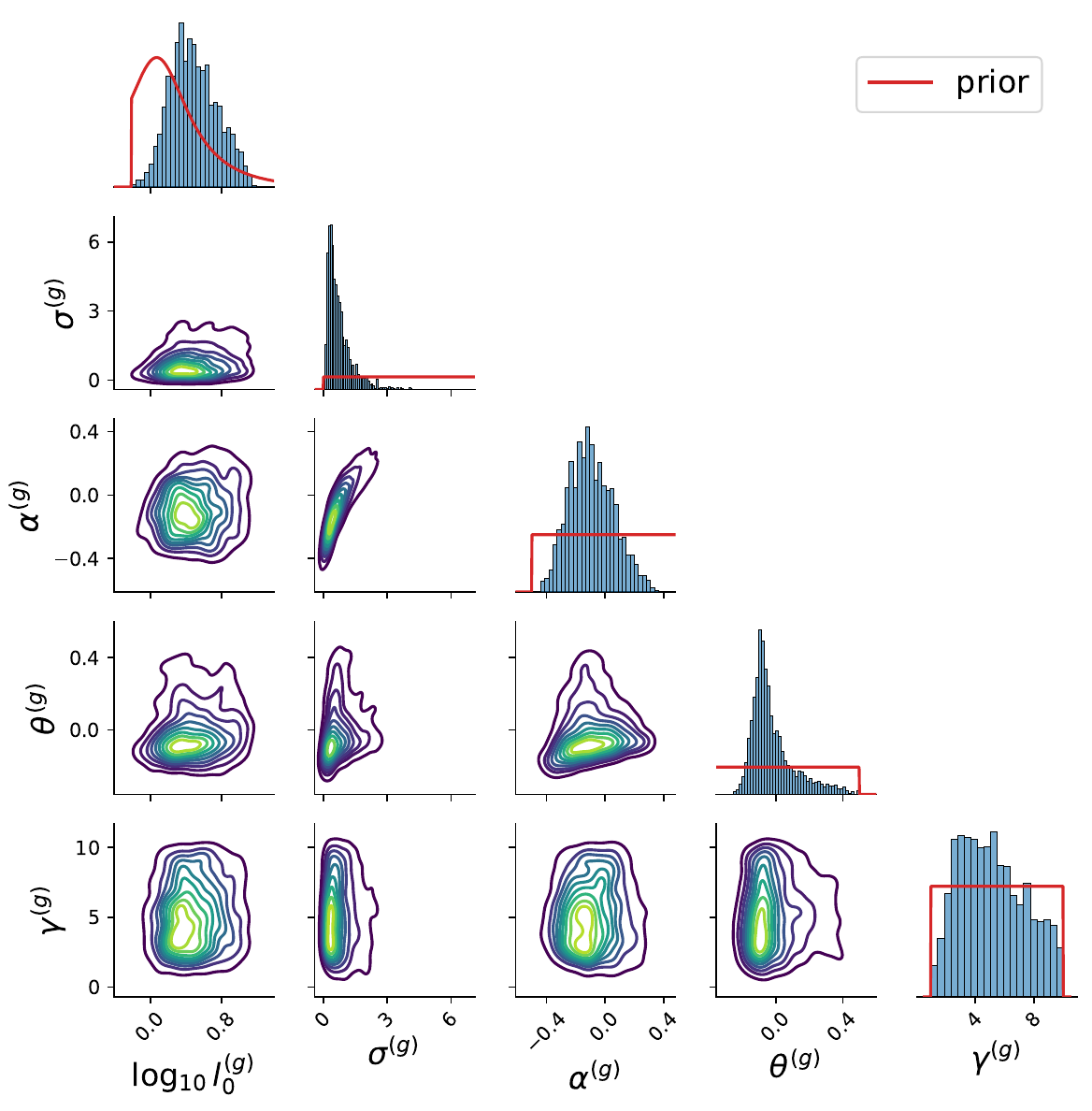}
    \includegraphics[scale=0.4]{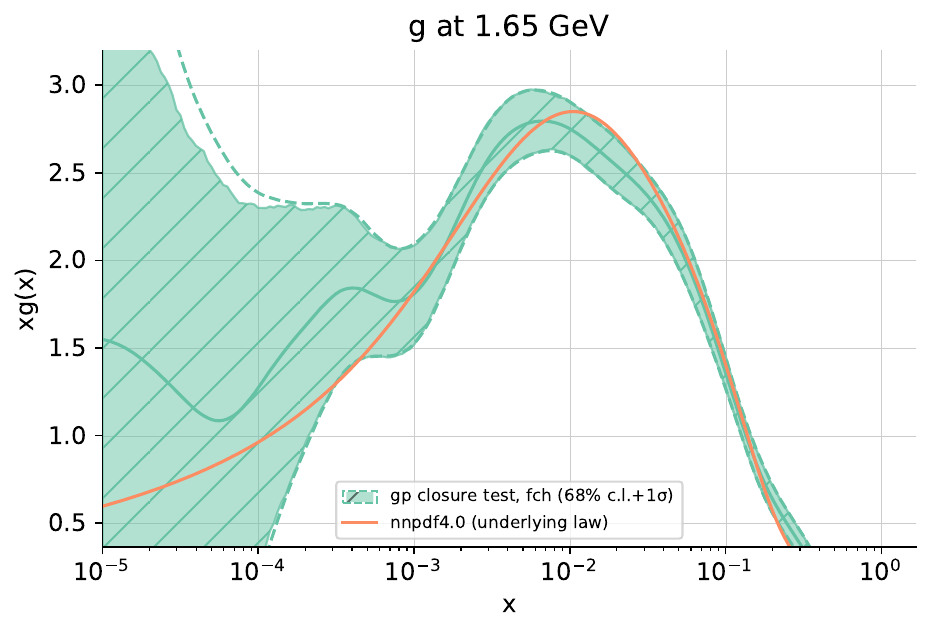}
    \includegraphics[scale=0.4]{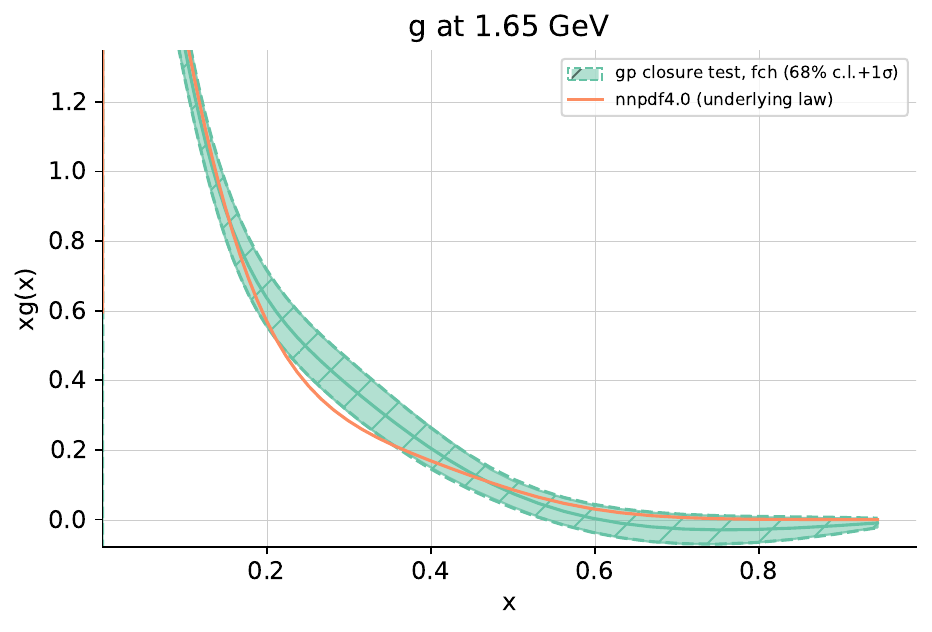}
    \caption{\sf Same as Fig.~\ref{fig:posterior_sigma} for the gluon.}
    \label{fig:posterior_g}
\end{figure}

Samples of the hyperparameters are drawn from their posterior distribution,
Eq.~\eqref{eq:inferenceDIS}, by means of nested sampling, as described at the beginning of this Section.
A representative example of the results for a single set of level-1 pseudo-data is given in Fig.~\ref{fig:posterior_sigma}. 
In the upper panel we report the posterior distributions for the hyperparameters characterising the $\Sigma$ PDF.
The PDF posterior is the mixture of the Gaussian posteriors, Eqs.~\eqref{eq:MeanPostData},~\eqref{eq:CovPostDataBis},
obtained for $N_\theta=100$ hyperparameter samples.
The final PDF set is built by sampling this mixture, generating $N^{\theta}_{\rm rep}=10$ Gaussian replicas for each
hyperparameter sample, for a total of $N_{\rm rep}=1000$ replicas,
see Sect.~\ref{sec:gp_posterior} and the lower panel of Fig.~\ref{fig:posterior_sigma}.
The analogous results for the gluon are shown in Fig.~\ref{fig:posterior_g}.
Most hyperparameters are well constrained by the data, with posteriors much narrower than their priors.
This is the case for $\sigma$, $\theta$ and $\gamma$ of the singlet and for $\sigma$, $\alpha$ and $\theta$ of
the gluon, the latter two showing a strong correlation between $\sigma$ and $\alpha$.
The posterior of the correlation length $l_0$ is instead close to its prior for both flavours,
and the large-$x$ exponent $\gamma$ of the gluon is only mildly constrained.
The small-$x$ exponent $\alpha$ of the singlet is pushed against the upper edge of its prior range, $\alpha=-0.01$,
which is imposed to ensure that the uncertainty does not vanish at small $x$ (see Sect.~\ref{sec:hyperparameter_priors}).
We observe how, for this specific set of level-1 pseudo-data, 
the underlying law is reproduced within uncertainties over the whole range of $x$.
The singlet lies at the upper edge of the band for $10^{-2}\lesssim x\lesssim 10^{-1}$,
while the gluon uncertainty grows rapidly for $x \lesssim 10^{-3}$, where the data provide little constraint.

\subsection{Closure test estimators}
\label{sec:ct_estimators}
In this Section we look at closure tests estimators in data space, starting from the 
normalised bias defined in Ref.~\cite{Barontini:2025lnl}.
We generate $N_{\rm L1}$ independent sets of level-1 pseudo-data $y^{(l)}$,
$l=1,\dots,N_{\rm L1}$, Eq.~\eqref{eq:level1_data}.
For each set of pseudo-data we compute the PDF posterior of Eqs.~\eqref{eq:MeanPostData},~\eqref{eq:CovPostDataBis},
including the $t_0$ iteration of the covariance matrix, keeping fixed the hyperparameter samples
obtained from nested sampling.
In other words, the hyperparameters are not re-inferred for each level-1 instance:
for each underlying law, we use the hyperparameter samples obtained from a single set of
level-1 pseudo-data, and the estimators defined below assess the faithfulness of the PDF
uncertainties for this given posterior distribution of the hyperparameters.
This makes the computation of the estimators over many level-1 instances inexpensive,
since for fixed hyperparameters the PDF posterior is known in closed form, but it implies
that the fluctuations of the hyperparameter posterior between different level-1 instances
are not accounted for. We have checked that our final results for closure test estimators are not affected by 
this approximation. 
For each fit we compute the central predictions
$\langle T \rangle^{(l)} = \FKtab \langle \mbf \rangle^{(l)}$ and the PDF covariance in data space
\begin{equation}
    \label{eq:pdf_cov_data}
    C^{(l)}_{\rm PDF} = \FKtab \, {\rm Cov}^{(l)}\left[\mbf\right] \FKtabT\,,
\end{equation}
where $\langle \mbf \rangle^{(l)}$ and ${\rm Cov}^{(l)}\left[\mbf\right]$ are the posterior mean and covariance
of Eq.~\eqref{eq:mc_estimates}, computed with the pseudo-data $y^{(l)}$ and the fixed hyperparameter samples $\theta_n$.
The covariance is the full posterior covariance of Eq.~\eqref{eq:mc_error_decomposed},
including both the average of the kernel posterior covariance over hyperparameter samples and the spread of the
posterior means $\mathbf{\tilde m}(\theta)$.
Since the number of data points is much larger than the number of PDF parameters,
$C^{(l)}_{\rm PDF}$ is singular and needs to be regularised.
Writing its eigen-decomposition as $C^{(l)}_{\rm PDF} = \sum_k \lambda_k v_k v_k^T$, we keep only the
$N_{\rm kept}$ eigen-directions with $\lambda_k > \lambda_{\rm max}/\kappa$, with $\kappa = 100$,
and define the normalised bias of the $l$-th fit as
\begin{equation}
    \label{eq:normalized_bias}
    B^{(l)} = \frac{1}{N_{\rm kept}} \sum_{k=1}^{N_{\rm kept}}
    \frac{\left[v_k^T\left(\langle T \rangle^{(l)} - T^{\rm L0}\right)\right]^2}{\lambda_k}\,.
\end{equation}
$B^{(l)}$ measures the distance between the central predictions and the underlying law in units
of the PDF uncertainty, along the directions that are constrained by the data.
The estimator is then obtained by averaging over the level-1 instances,
\begin{equation}
    \label{eq:Rb}
    R_b = \sqrt{\frac{1}{N_{\rm L1}} \sum_{l=1}^{N_{\rm L1}} B^{(l)}}\,,
\end{equation}
Since $R_b^2$ is the average of squared normalised deviations from the underlying law,
it measures faithfulness in the sense of Ref.~\cite{Barontini:2025lnl}, i.e.\ whether the PDF uncertainty
is on average as large as the actual deviation of the central predictions from the underlying law,
whether this deviation is due to a systematic bias or to fluctuations.
$R_b = 1$ for faithful uncertainties, while $R_b > 1$ ($R_b < 1$) signals uncertainties which are smaller
(larger) than the total deviation from the underlying law.
The uncertainty on $R_b$ due to the finite number of level-1 instances is estimated
by bootstrapping over the $N_{\rm L1}$ fits.

The estimator of Eq.~\eqref{eq:Rb} tests the uncertainties in data space,
along the directions constrained by the data. To check the uncertainties of the PDFs themselves,
and to identify which flavours and which $x$ regions are responsible for a possible deviation,
we also compute pulls in PDF space, using the same $N_{\rm L1}$ level-1 fits.
Considering any PDF $f(x_i)$ at the fitting scale $Q_0$, 
either one of the fitted flavours of the evolution basis or a combination of them, 
for each level-1 fit we compute the posterior mean and standard deviation using Eq.~\eqref{eq:mc_estimates},
\begin{equation}
    \langle f(x_i) \rangle^{(l)} = \langle \mbf \rangle^{(l)}\,,\qquad
    \sigma^{(l)}_f(x_i) = \sqrt{{\rm Cov}^{(l)}\left[\mbf\right]}\,,
\end{equation}
and define the pull with respect to the underlying law
\begin{equation}
    \label{eq:pdf_pull}
    P_f^{(l)}(x_i) = \frac{\langle f(x_i) \rangle^{(l)} - f^{\rm true}(x_i)}{\sigma^{(l)}_f(x_i)}\,,
\end{equation}
where $f^{\rm true}(x_i)$ is computed from the input set at $Q_0$ on the same $x$ grid.
For each PDF and $x_i$ we then consider the mean and the root mean square of the pull over the level-1 instances,
\begin{equation}
    \label{eq:pull_mean_rms}
    \overline{P}_f(x_i) = \frac{1}{N_{\rm L1}} \sum_{l=1}^{N_{\rm L1}} P_f^{(l)}(x_i)\,,\qquad
    {\rm rms}\left[P_f\right](x_i) = \sqrt{\frac{1}{N_{\rm L1}} \sum_{l=1}^{N_{\rm L1}} \left(P_f^{(l)}(x_i)\right)^2}\,.
\end{equation}
For faithful uncertainties the pulls are distributed as a standard normal,
so that $\overline{P}_f = 0$ and ${\rm rms}\left[P_f\right]=1$.
A mean pull different from zero, beyond its statistical uncertainty
given by the standard deviation of the pulls divided by $\sqrt{N_{\rm L1}}$, signals a bias of the methodology,
i.e.\ a systematic shift of the central value which is not due to the fluctuations of a single set of level-1 data.
The rms pull measures the faithfulness of the uncertainty: in the absence of a bias,
${\rm rms}\left[P_f\right] < 1$ (${}>1$) for overestimated (underestimated) uncertainties.
We note however that
${\rm rms}\left[P_f\right]^2 = \overline{P}_f^{\,2} + {\rm Var}\left[P_f\right]$, 
so that a bias increases the rms pull even when the uncertainties are correctly estimated.
An rms pull larger than one therefore signals underestimated uncertainties only if the
mean pull is compatible with zero, and the two quantities must be looked at together.
Pulls are computed at $x_i$ ranging from $10^{-5}$ to $1$, taking the nearest nodes of the $x$ grid of the fit.
Note that the pulls at different $x_i$, and of different PDFs, are correlated,
since they are obtained from the same posterior.
As for the normalised bias, the hyperparameter samples are kept fixed to those of the nested sampling described above.

\subsection{Closure test results}
\label{sec:ct_results}
We consider two different underlying laws: MSHT20 NNLO, in which charm is generated perturbatively
from a scale below $m_c$, and NNPDF4.0 NNLO, in which charm is fitted at $Q_0 = 1.65$~GeV and has a non-vanishing component
at large $x$. The two closure tests therefore check whether the methodology is able 
to reproduce two different underlying laws, showing different qualitative features 
among which a charm PDF compatible with zero at large $x$ and one which is not.
For both underlying laws we generate $N_{\rm L1} = 100$ sets of level-1 pseudo-data
and compute the estimators defined above, using two $t_0$ iterations of the covariance matrix.
For the normalised bias of Eq.~\eqref{eq:Rb} we find
\begin{align}
    \label{eq:Rb_result_fc}
    &R_b^{\rm MSHT20} = 0.867 \pm 0.019\,,  \nonumber \\
    &R_b^{\rm NNPDF4.0} = 0.882 \pm 0.019\,, 
\end{align}
with errors from bootstrapping over the level-1 instances. 
The two results are compatible with each other, i.e.\ they do not depend on the underlying law.
Both are significantly below one, indicating conservative uncertainties. The same range of values was 
found in Ref.~\cite{Barontini:2025lnl} for the normalised bias of the NNPDF4.0 closure test.

As representative examples, mean and rms pulls of Eq.~\eqref{eq:pull_mean_rms} 
for gluon, singlet, $xc^+ = x(c+\bar c)$ and the non-singlet distribution $T_3$ 
are shown in Fig.~\ref{fig:pulls_fc} 
over the whole $x$ grid of the fit, up to $x=1$ (where all pulls vanish, 
since there the PDFs are fixed to zero by the kinematic limit, Sect.~\ref{sec:sumrules}).
Looking at the results with NNPDF4.0 as underlying law, PDFs are well reconstructed in the data region,
$10^{-4}\lesssim x \lesssim 0.5$, with mean pull at most $0.6$ in absolute value
and rms pull between $0.4$ and $1.1$, indicating faithful or conservative uncertainties.
The only exception is the gluon, showing a mean pull of about $1$ at $x\simeq 0.2$ 
and rms pulls of about $1.2$.
At large $x$, $x \gtrsim 0.5$, deviations from the underlying law are instead visible.
The rms pull of $c^+$ goes up to $1.6$ for $x\sim 0.9$.
Since its mean pull simultaneously decreases to about $-1.6$, while the standard deviation of the pulls is about $0.5$,
the rms pull larger than one points to a bias of the central value, rather than to an underestimation of the uncertainties. 
The same holds for the singlet, which shows an even larger bias at $x\simeq 0.9$.
Similar qualitative features can be observed in the results with MSHT20 as underlying law,
including the positive gluon pulls at $x\simeq 0.2$, 
the main difference being a larger negative bias of the gluon at large $x$, visible in the plot at $x\simeq 0.7$. 
Since the large-$x$ bias visible in the singlet and $c^+$ does not depend on the underlying law, 
it is a feature of the methodology.
The likely cause of this is the large posterior correlation length, $l_0\simeq 2$--$4$, which makes the GP almost rigid at large $x$,
so that the PDF shape in the large-$x$ extrapolation region, where no data are available, 
is determined by the data at $x\lesssim 0.5$ and by the mean function.
Alternative models with, for example, shrinking correlation lengths at large $x$ might be investigated 
to alleviate this issue. In this study we will not investigate alternative options, but we will
notice in the next Section how positivity constraints help in reducing this bias.

At small $x$, $x\lesssim 10^{-4}$, instead the results depend on the underlying law:
for MSHT20 we find large positive pulls for the singlet and the gluon, not visible for the NNPDF4.0 case.
At $x\simeq 10^{-5}$, where there are no data, the standard deviation of the pulls is about $0.1$ 
and the rms pull coincides with the mean pull: the pull is the same for all the level-1 instances, 
i.e.\ the posterior is determined by the prior and not by the data,
and these pulls signal that the prior does not accommodate the small-$x$ behaviour of the MSHT20 singlet and gluon, 
while it is compatible with that of NNPDF4.0.
This is a general feature of the extrapolation regions: 
there the results are determined by the prior rather than by the data,
and closure tests can only assess whether the prior accommodates the behaviour of the chosen underlying law.
The effect is even more evident for $T_3$, whose small-$x$ behaviour is fixed by the prior.
In the GP fit, the prior on the hyperparameters of $T_3$, $\alpha,\theta\geq 0$ (see Table~\ref{tab:hyperparameter_priors}),
forces $xT_3$ to vanish in the absence of data, i.e.\ this is an assumption of the model rather than a result of the fit.
This assumption is satisfied by NNPDF4.0, for which $xT_3$ is small at small $x$, 
but not by MSHT20, for which we find mean pulls between $-3.0$ and $-3.5$, 
with a standard deviation below $0.1$ over the level-1 instances, see Fig.~\ref{fig:pulls_fc}.
The GP prior is in this respect similar to the one of \texttt{n3fit}, in which the integrability of $T_3$
and $T_8$, i.e.\ $xT_3,\,xT_8\to 0$ as $x\to 0$, is imposed~\cite{NNPDF:2021njg}.

\subsection{Impact of positivity: closure tests}
\begin{figure}
    \centering
    \includegraphics[width=0.49\textwidth]{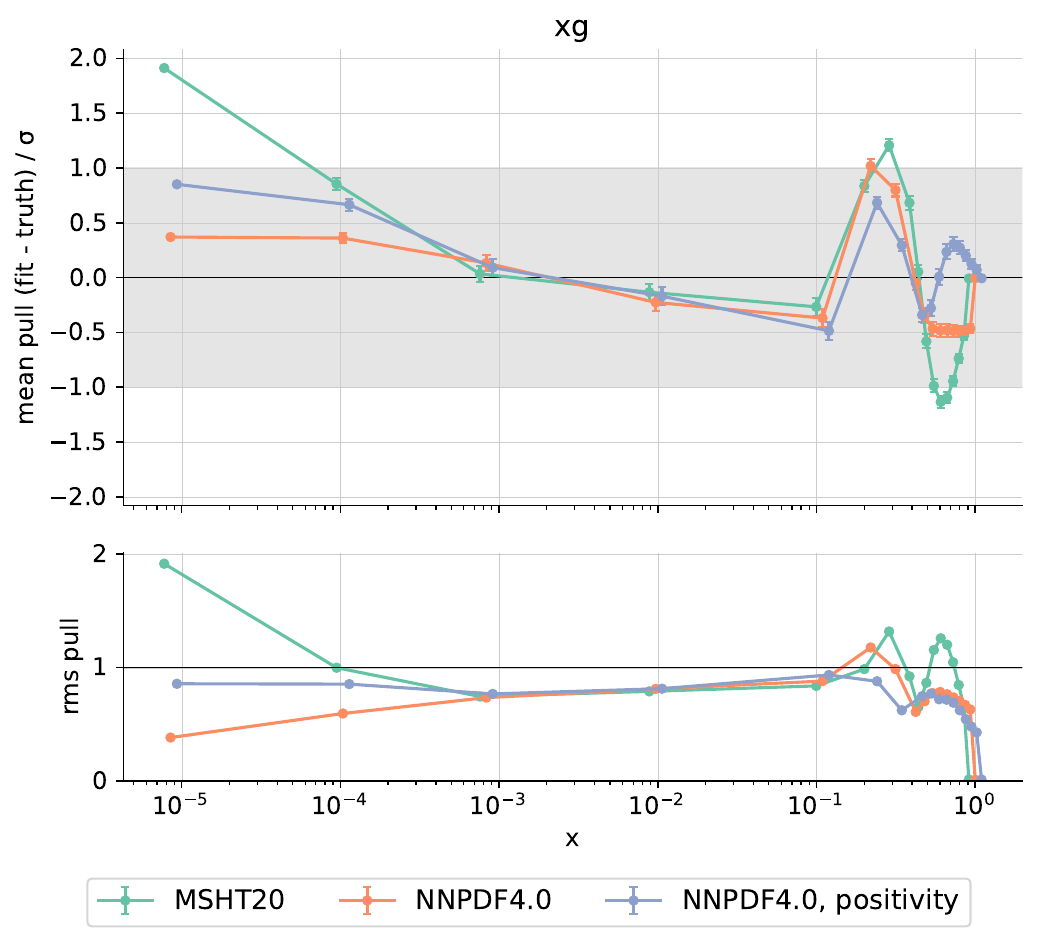}
    \includegraphics[width=0.49\textwidth]{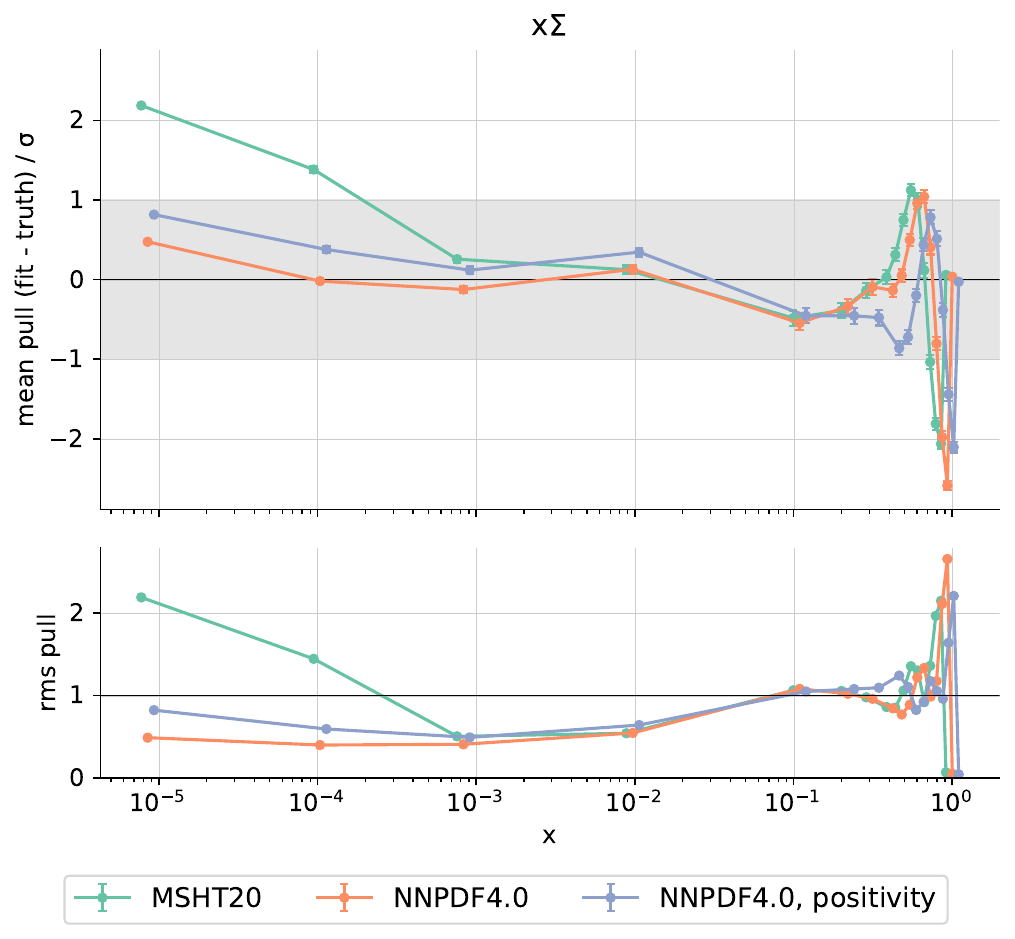}
    \includegraphics[width=0.49\textwidth]{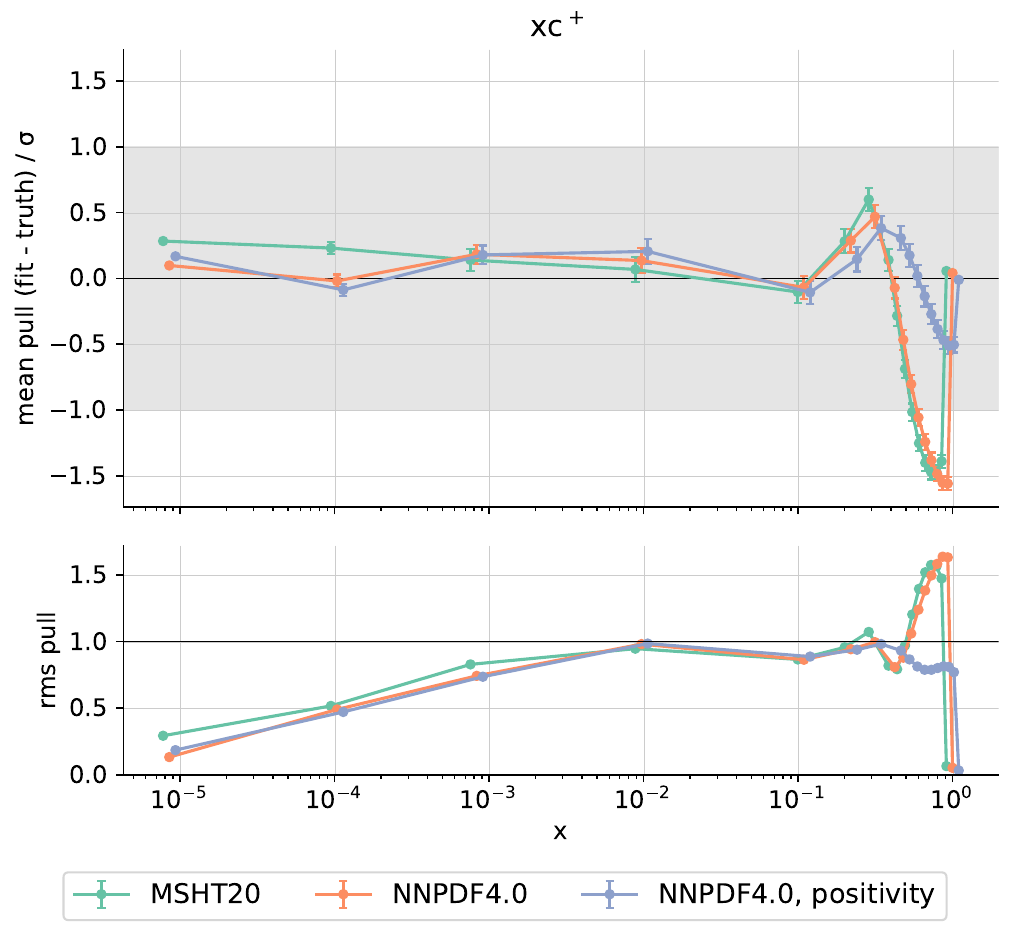}
    \includegraphics[width=0.49\textwidth]{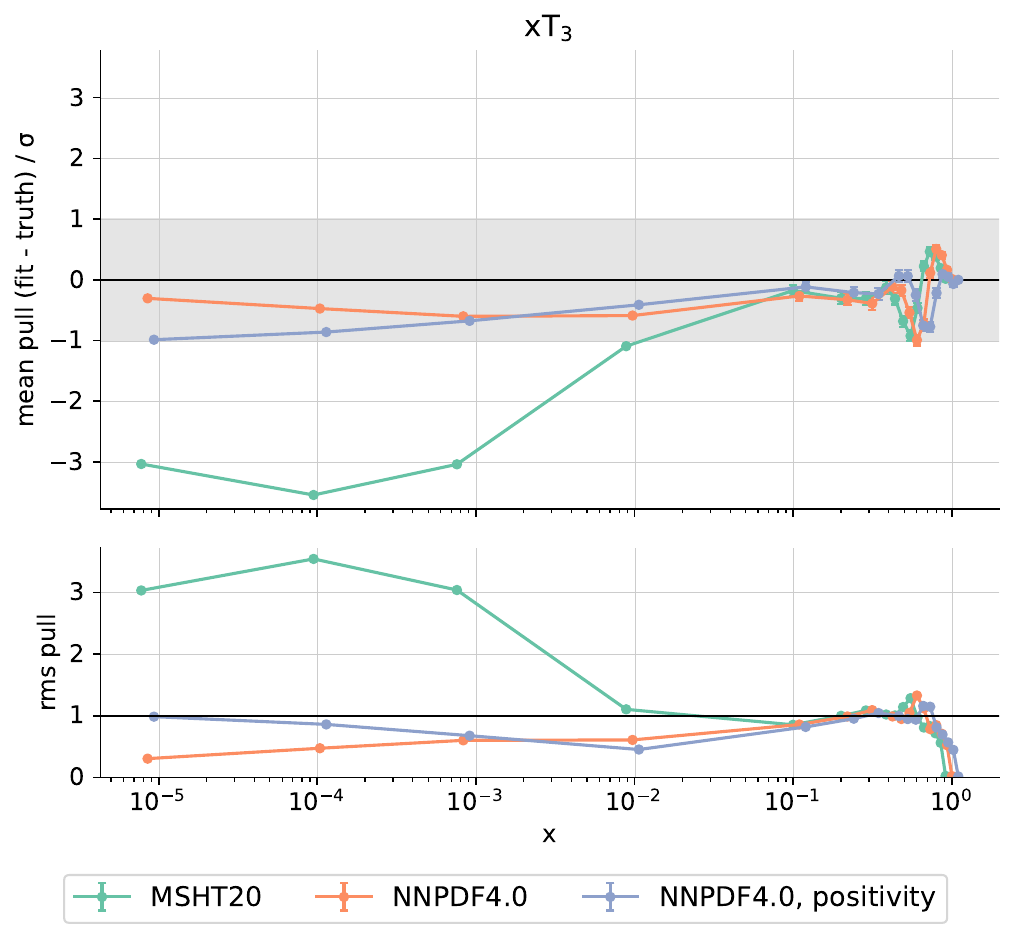}
    \caption{\sf Closure tests with fitted charm: mean pull (upper panels) and rms pull (lower panels) of
    $xg$ (top left), $x\Sigma$ (top right), $xc^+ = x(c+\bar c)$ (bottom left) and $xT_3$ (bottom right) at $Q_0$,
    Eqs.~\eqref{eq:pdf_pull},~\eqref{eq:pull_mean_rms}, over $N_{\rm L1}=100$ sets of level-1 pseudo-data,
    for MSHT20 (green) and NNPDF4.0 (orange) as underlying law, and for NNPDF4.0 as underlying law
    with the positivity penalty of Eq.~\eqref{eq:positivity_penalty} with $\lambda=1$ (blue), over the whole $x$ grid of the fit up to $x=1$.
    The error bars on the mean pull are the standard deviation of the pulls divided by $\sqrt{N_{\rm L1}}$, and the
    grey band corresponds to $|\overline{P}_f| \leq 1$.}
    \label{fig:pulls_fc}
\end{figure}

\begin{figure}
    \centering
    \includegraphics[scale=0.4]{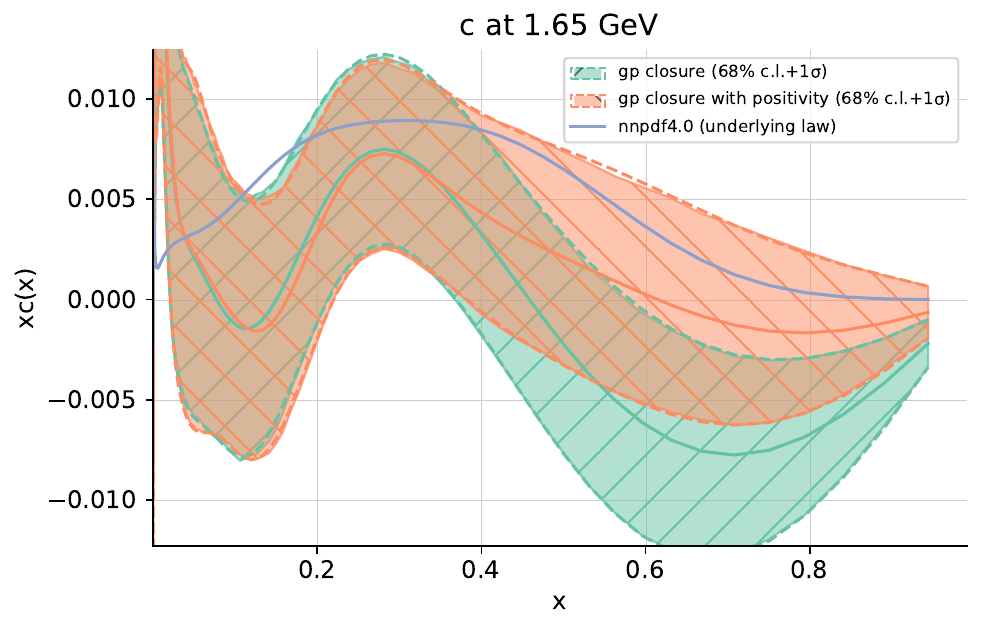}
    \includegraphics[scale=0.4]{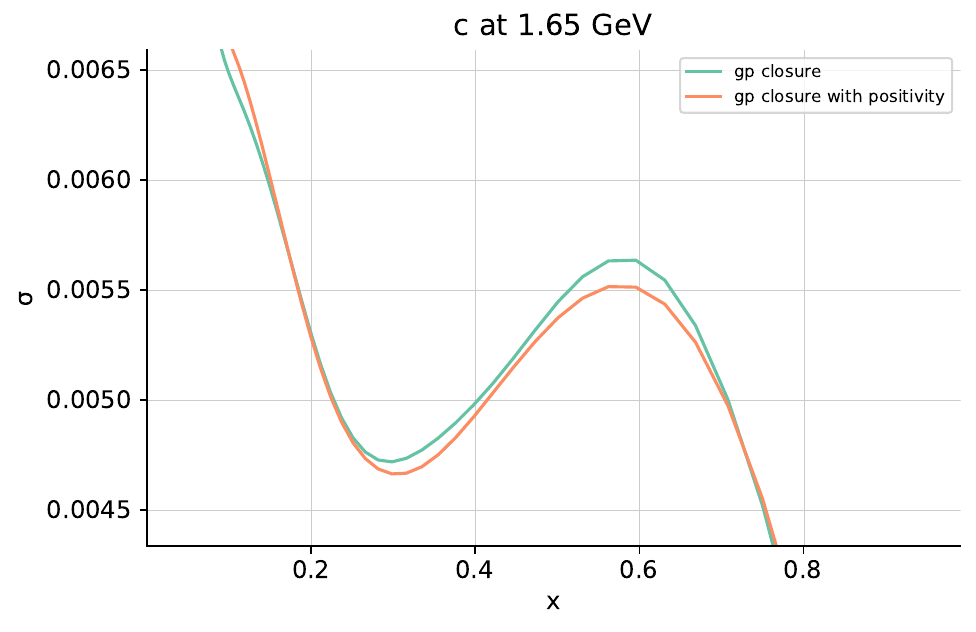}
    \caption{\sf Closure test with NNPDF4.0 as underlying law, for a single set of level-1 pseudo-data:
    $xc$ at $Q_0=1.65$~GeV on a linear scale in $x$ (left) and the corresponding standard deviation (right),
    without positivity (green) and with the positivity penalty of Eq.~\eqref{eq:positivity_penalty} with $\lambda=1$ (orange).
    The PDFs are compared with the underlying law (blue line), and the bands are 68\% c.l.\ intervals.}
    \label{fig:pdfs_pos_c}
\end{figure}

\begin{figure}
    \centering
    \includegraphics[scale=0.62]{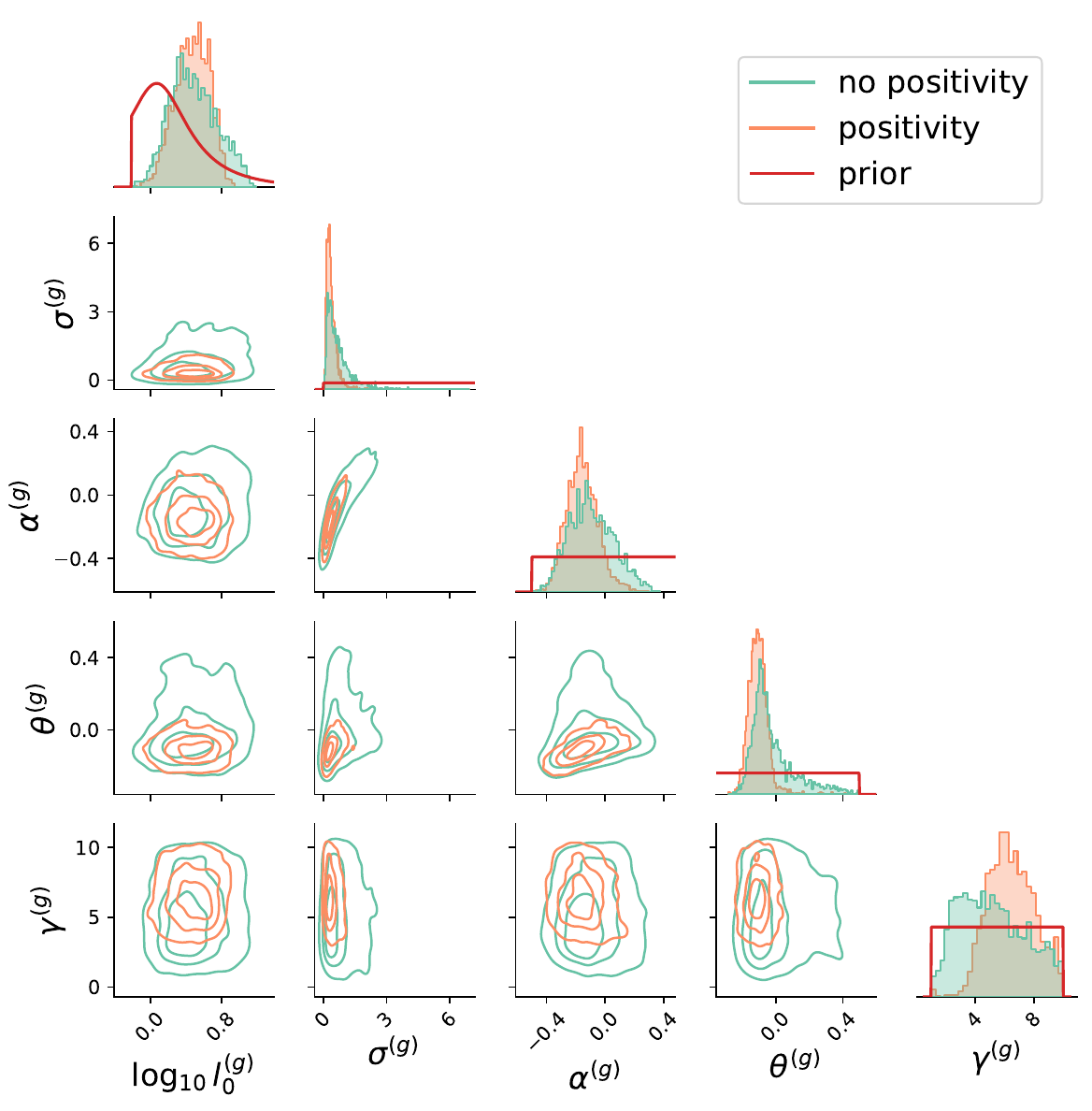}
    \includegraphics[scale=0.4]{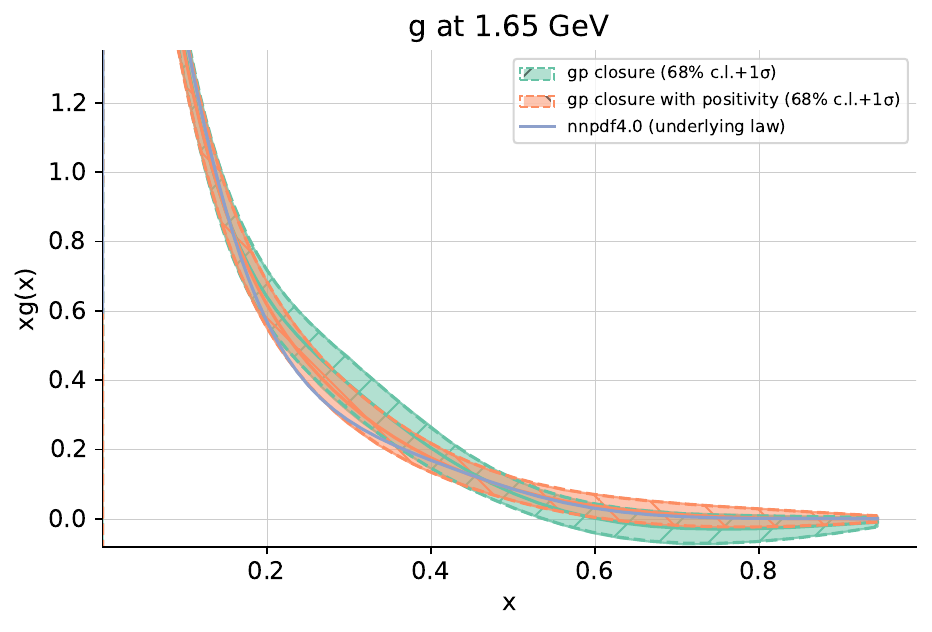}
    \includegraphics[scale=0.4]{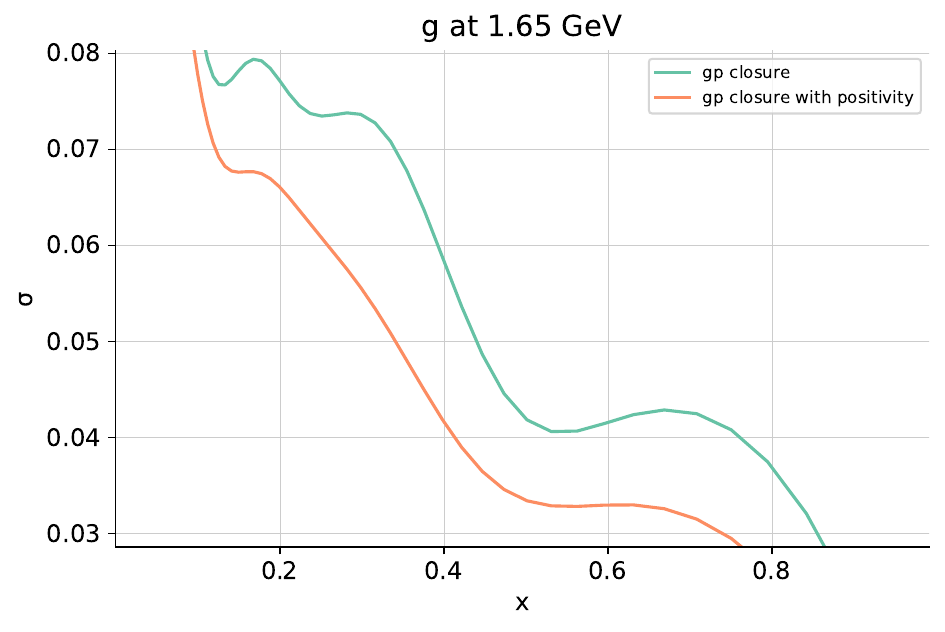}
    \caption{\sf Same as Fig.~\ref{fig:pdfs_pos_c} for the gluon.
    Top: posterior distributions of the gluon hyperparameters, with the prior shown in red;
    the contours enclose about 32\%, 68\% and 95\% of the samples.
    Bottom: $xg$ at $Q_0=1.65$~GeV on a linear scale in $x$ (left) and the corresponding standard deviation (right).}
    \label{fig:pdfs_pos}
\end{figure}

In order to assess the effect of positivity, we repeat the closure test with NNPDF4.0 
as underlying law including the penalty of Eq.~\eqref{eq:positivity_penalty} with $\lambda=1$.
Since NNPDF4.0 was originally produced using positivity constraints, we expect this to remove 
part of the large-$x$ bias observed in the previous Section.
We note that, since the penalty acts only on the hyperparameters, Sect.~\ref{sec:positivity}, 
for given $\theta$ the PDF posterior is the same Gaussian as without positivity, Eqs.~\eqref{eq:MeanPostData},~\eqref{eq:CovPostDataBis}.
The estimators, computed with the hyperparameter samples of the fit with positivity, 
therefore fully account for its effect, which comes entirely from the selection of different hyperparameters.
The effect of positivity on the hyperparameter posteriors of the gluon is shown in the upper 
panel of Fig.~\ref{fig:pdfs_pos}, as a representative example: 
the net effect of positivity is to cut away some regions in hyperparameter space,
delivering somewhat narrower posteriors.
The normalised bias computed over the same $N_{\rm L1}=100$ sets of level-1 pseudo-data is unaffected, 
$R_b = 0.873 \pm 0.019$ compared to $0.882 \pm 0.019$ without positivity.
The pulls of $g$, $\Sigma$ and $c^+$ with positivity are compared to those without positivity
in Fig.~\ref{fig:pulls_fc}.
It is immediately evident how positivity removes most of the large-$x$ bias of $c^+$,
now showing a mean pull of at most $0.5$ in absolute value, and a rms pull of about $0.8$.
Similarly, the positive bias of the gluon at $x\simeq 0.2$ is reduced, 
while the large-$x$ bias of the singlet is not removed, despite now being less severe. 
We conclude therefore that positivity provides additional constraints 
in the large-$x$ extrapolation region, which correct the shape of $c^+$ and $g$, and only partly that of the singlet.
The effect of positivity on the large-$x$ charm and gluon and on their uncertainties 
is shown in Figs.~\ref{fig:pdfs_pos_c} and~\ref{fig:pdfs_pos}, 
respectively, for a single set of level-1 pseudo-data.
Without positivity the central values of $c$ become negative for $x \gtrsim 0.5$, while the
underlying law is positive; with positivity it is moved upwards and the underlying law is within the uncertainty band.
The uncertainty is essentially unchanged. For the gluon, positivity moves upwards the central value, 
which is negative for $x\gtrsim 0.5$ without positivity, and reduces the uncertainty over the whole large-$x$ region.


%% file: results_real_data.tex
In this Section we perform fits on real data at NNLO and aN$^3$LO,
and compare our results with those obtained with the NNPDF methodology, implemented in
\texttt{n3fit}, which relies on the exact same theory and data settings 
but differs from ours both in the parametrisation of the PDFs
and in the treatment of their uncertainties.
We recall that \texttt{n3fit} parametrises the PDFs at $Q_0$ 
using as a default the evolution basis of Eq.~\eqref{eq:evol_basis} by means of a single neural network, 
multiplied by preprocessing factors $x^{1-\alpha_a}(1-x)^{\beta_a}$, 
and propagates the experimental uncertainties with the Monte Carlo replica method: 
the network is fitted to an ensemble of pseudo-data replicas, fluctuated around the
experimental central values according to the experimental covariance matrix, using cross-validation
to avoid overfitting, and the final PDF set is given by the ensemble of fitted replicas.
Comparing results from GP and \texttt{n3fit} allows us to cross-check the new GP methodology against the established
NNPDF one, and isolate PDF features driven by data and N$^3$LO theory from those driven by the methodology, 
as done in Ref.~\cite{Cruz-Martinez:2026rct} considering Hessian and neural network fits 
within the \texttt{FPPDF} framework.
The fits we discuss here are performed on the same DIS dataset used in the closure tests of Sect.~\ref{sec:closure}
(see Tab.~2.1 of Ref.~\cite{NNPDF:2021njg}), for a total of $N_{\rm dat}=2764$ data points,
with the model and priors of Sect.~\ref{sec:model_constraints}.
We have produced results at both NNLO and approximate N$^3$LO (aN$^3$LO), 
including in the covariance matrix the theory uncertainties due to missing higher orders (MHOU, 7-point prescription)
and, for the aN$^3$LO case, the incomplete higher-order uncertainties (IHOU) associated with the approximate N$^3$LO
ingredients, as described in Sect.~\ref{sec:theory_cov}.
In particular, in terms of the NNLO and N$^3$LO information used here, we rely on
the same evolved grids as in Ref.~\cite{NNPDF:2024nan}, 
corresponding to a fitting scale of $Q_0=1.65$~GeV, fitted charm, 
$\alpha_s\left(m_Z\right) = 0.118$ and the $\overline{\mathrm{MS}}$ renormalisation scheme. 
Additional technical parameters and theory settings follow exactly those of Ref.~\cite{NNPDF:2024nan}.
The $t_0$ covariance matrix is built from NNPDF4.0 and iterated twice, see Sect.~\ref{sec:theory_cov}.
\begin{figure}
    \centering
    \includegraphics[scale=0.38]{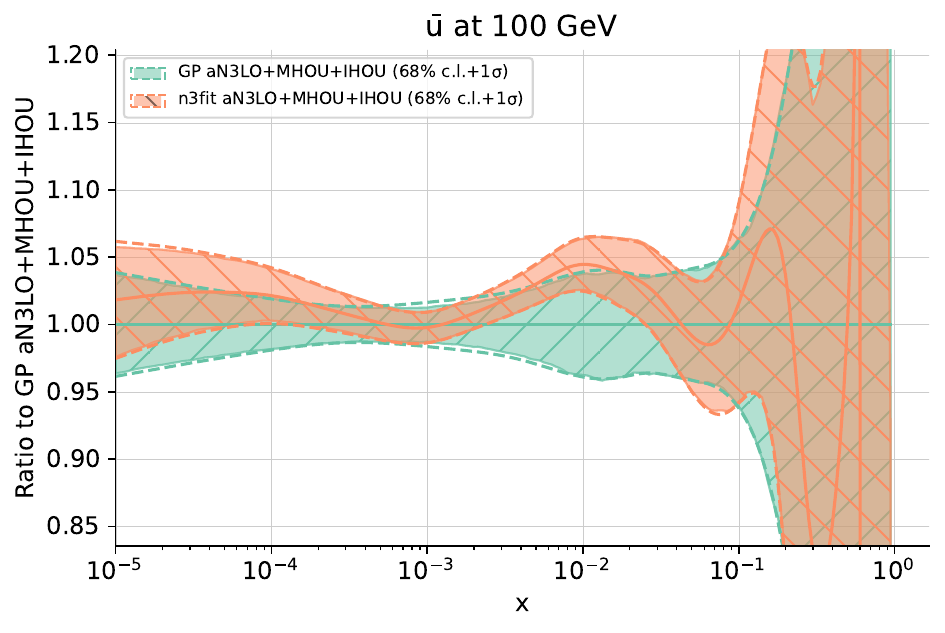}
    \includegraphics[scale=0.38]{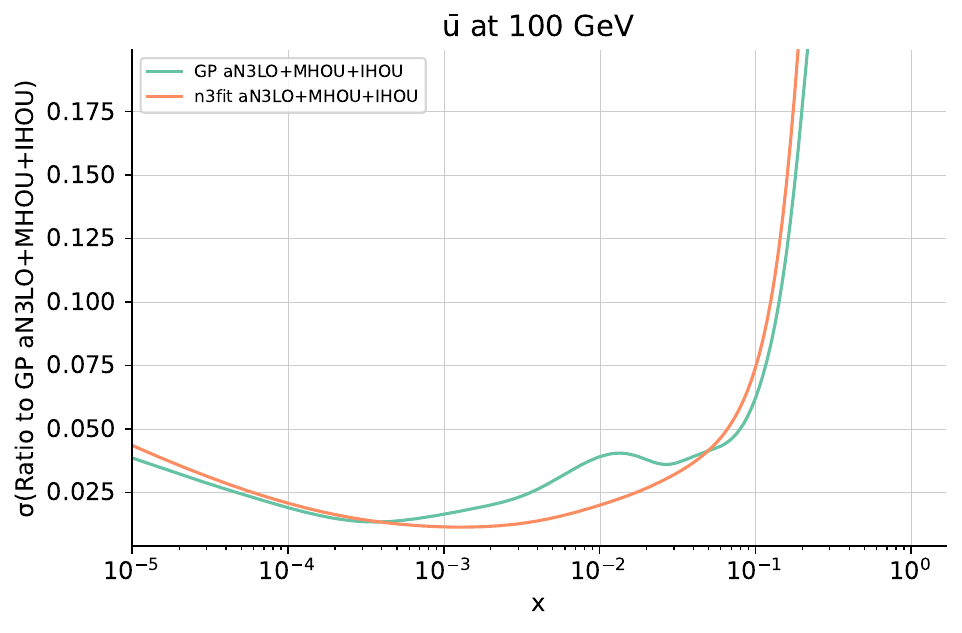}
    \includegraphics[scale=0.38]{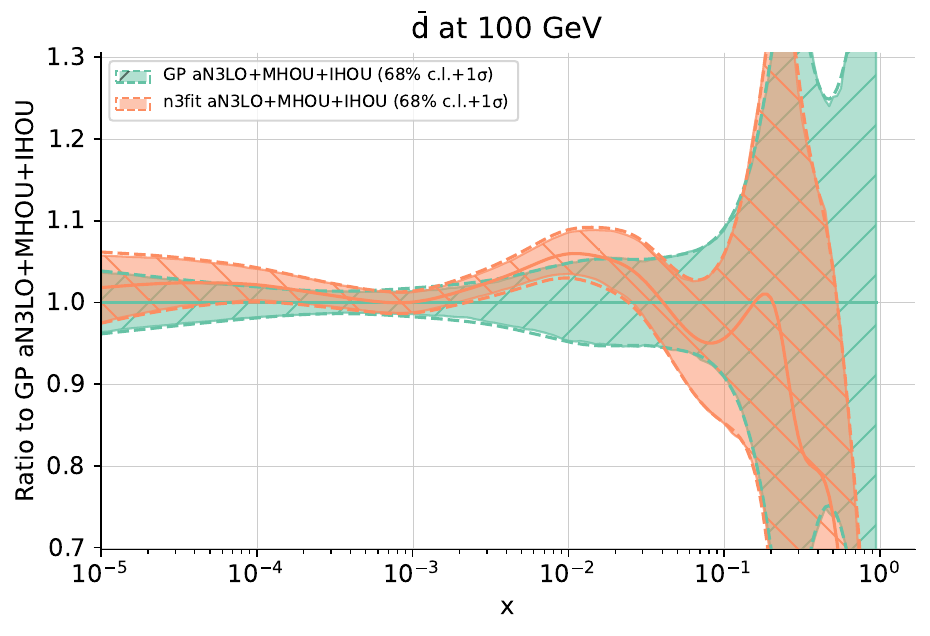}
    \includegraphics[scale=0.38]{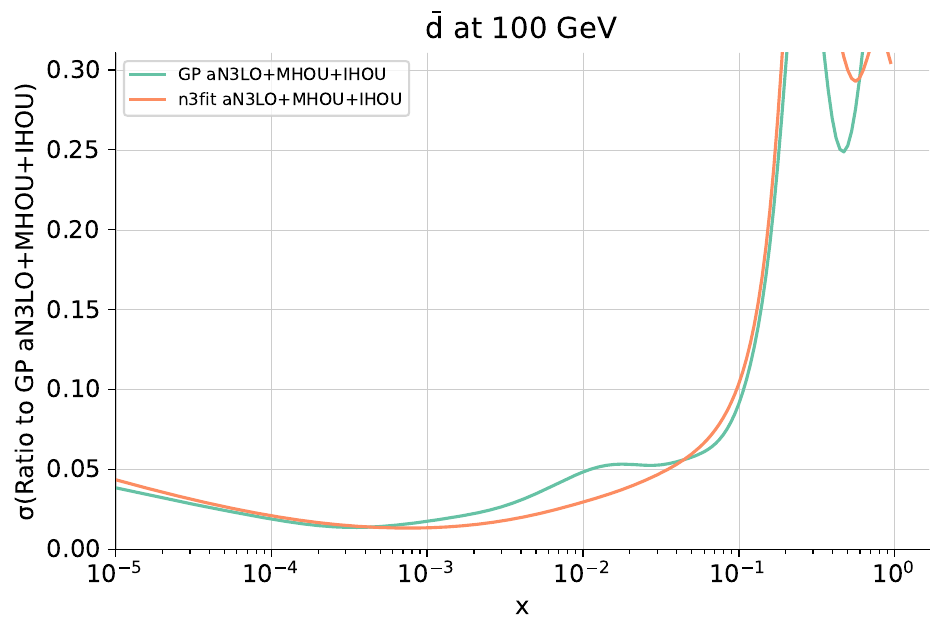}
    \includegraphics[scale=0.38]{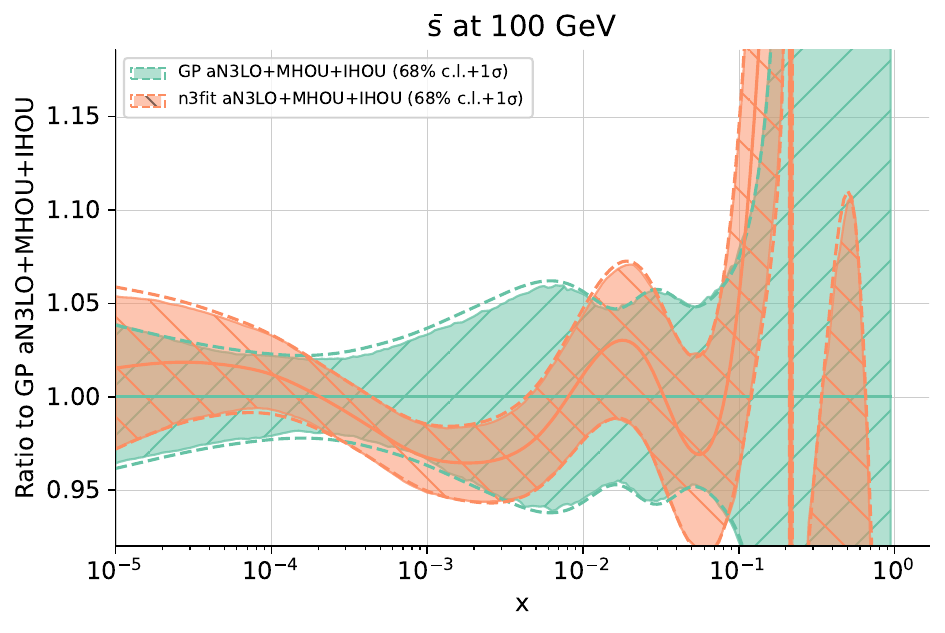}
    \includegraphics[scale=0.38]{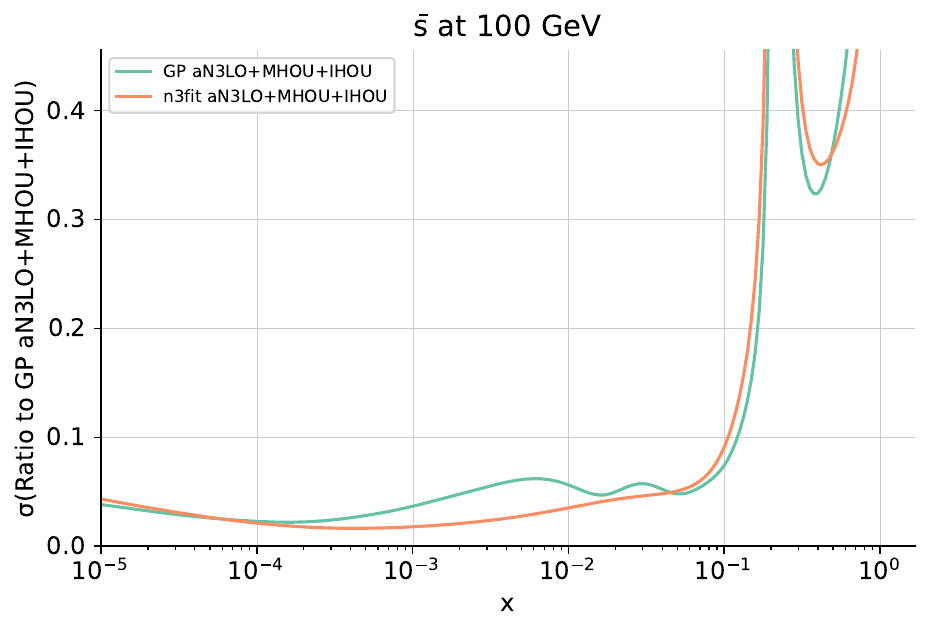}
    \includegraphics[scale=0.38]{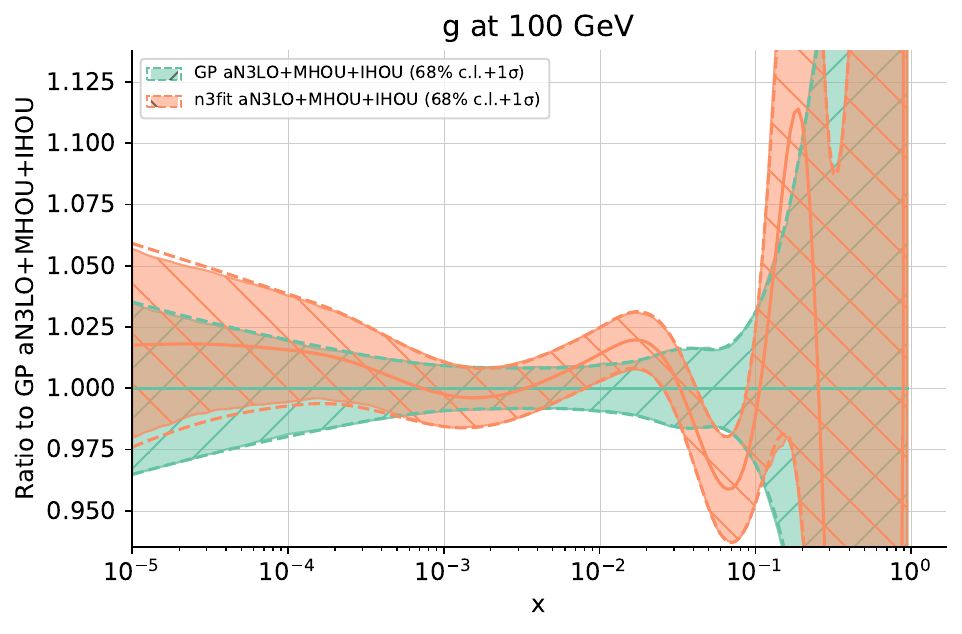}
    \includegraphics[scale=0.38]{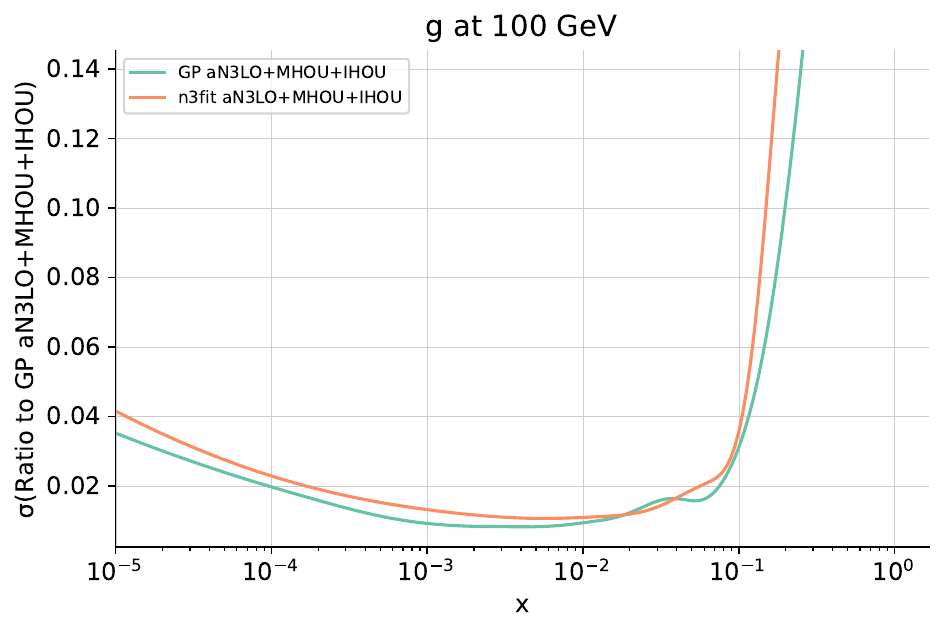}
    \caption{\sf The antiquarks $x\bar u$, $x\bar d$ and $x\bar s$ and the gluon $xg$ (from top to bottom) at 100 GeV from the GP
    and \texttt{n3fit} fits at aN$^3$LO, with the theory covariance matrix for MHOU and IHOU, normalised to the GP central value (left),
    and the corresponding uncertainties, also normalised to the GP central value (right).
    The GP replicas are sampled from the mixture over the hyperparameter samples, Sect.~\ref{sec:gp_posterior}.}
    \label{fig:res_real_data_antiquarks_100GeV_log}
\end{figure}
\begin{figure}
    \centering
    \includegraphics[scale=0.38]{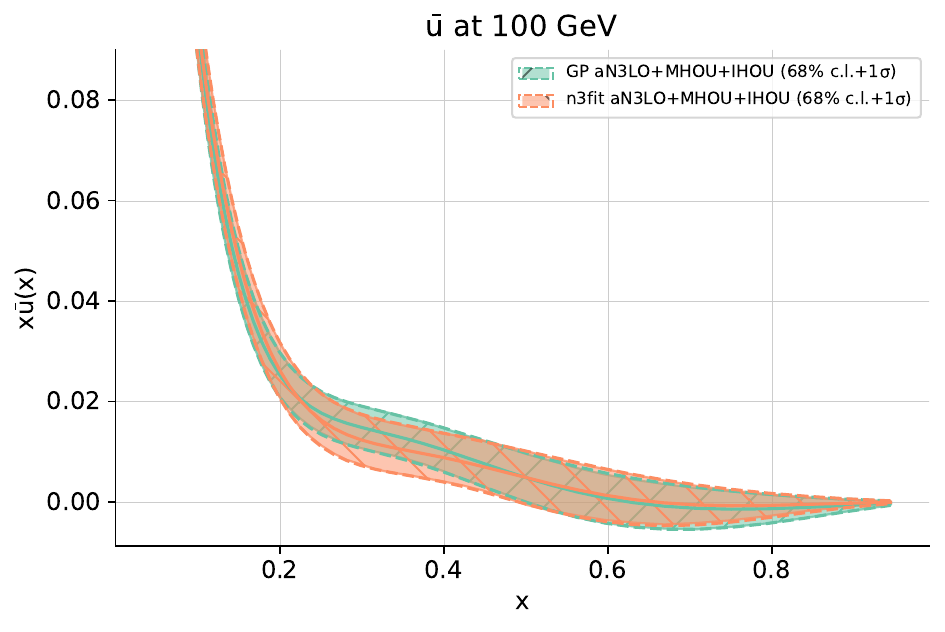}
    \includegraphics[scale=0.38]{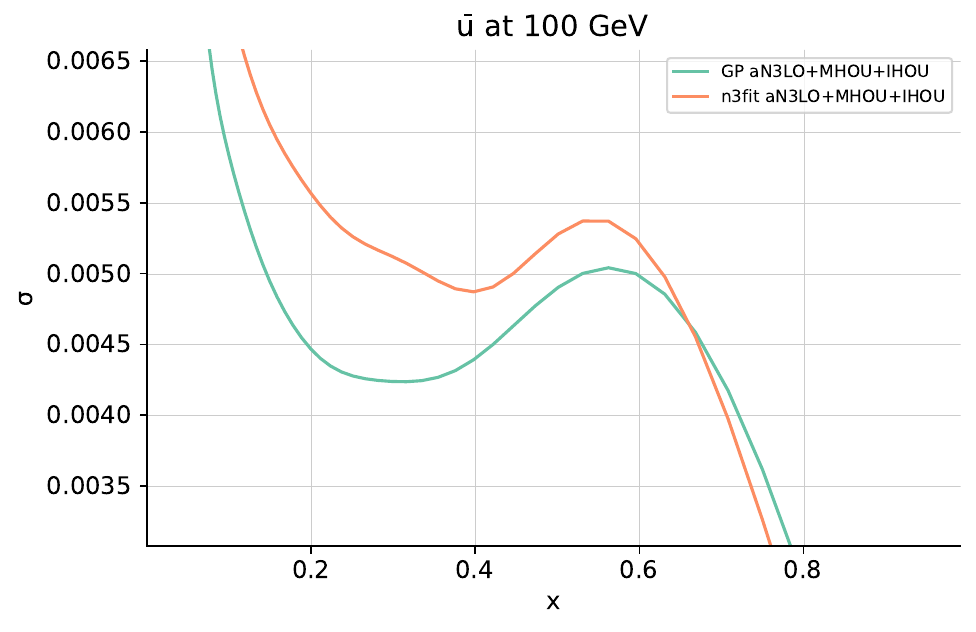}
    \includegraphics[scale=0.38]{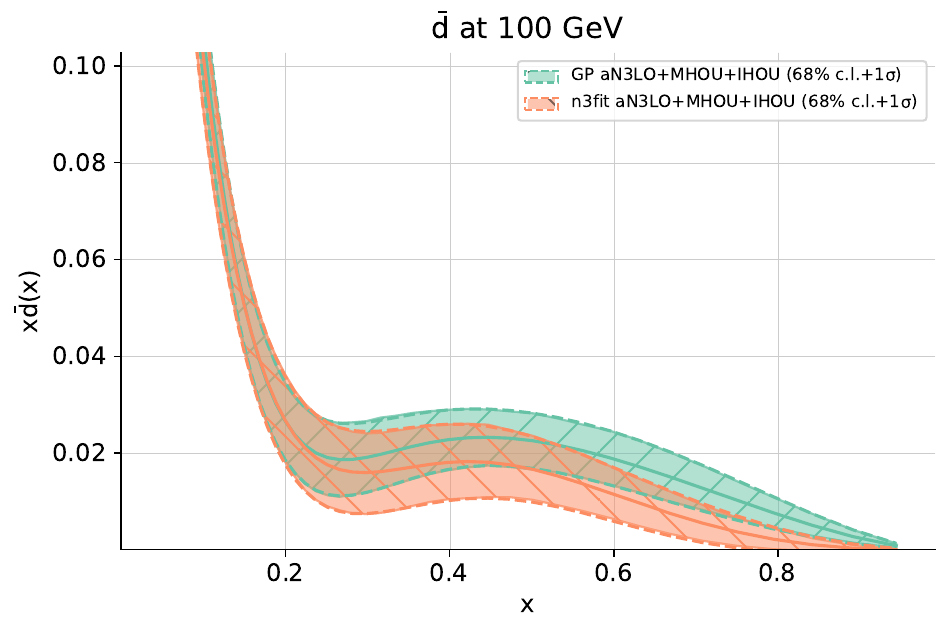}
    \includegraphics[scale=0.38]{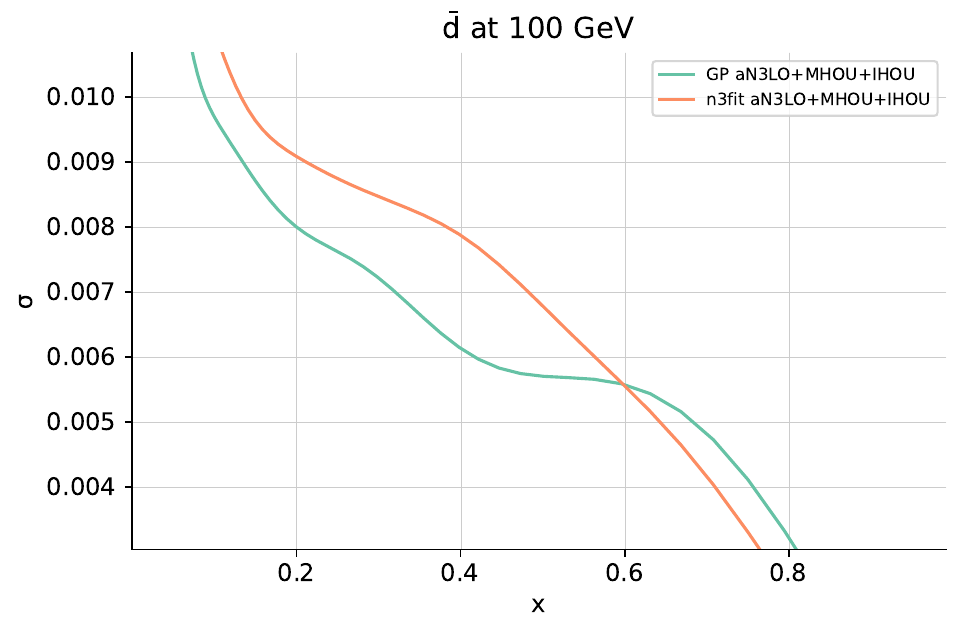}
    \includegraphics[scale=0.38]{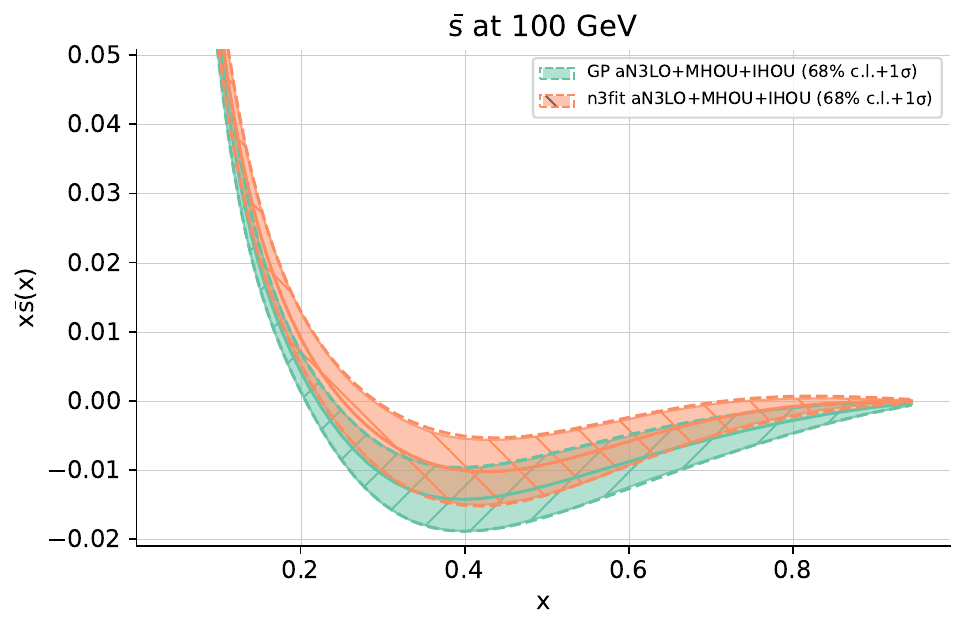}
    \includegraphics[scale=0.38]{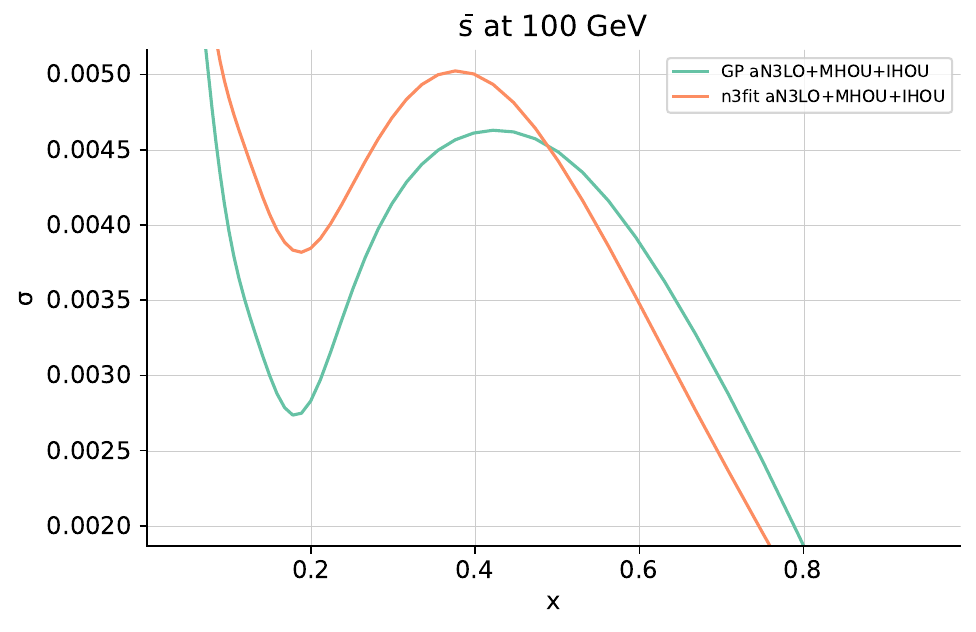}
    \includegraphics[scale=0.38]{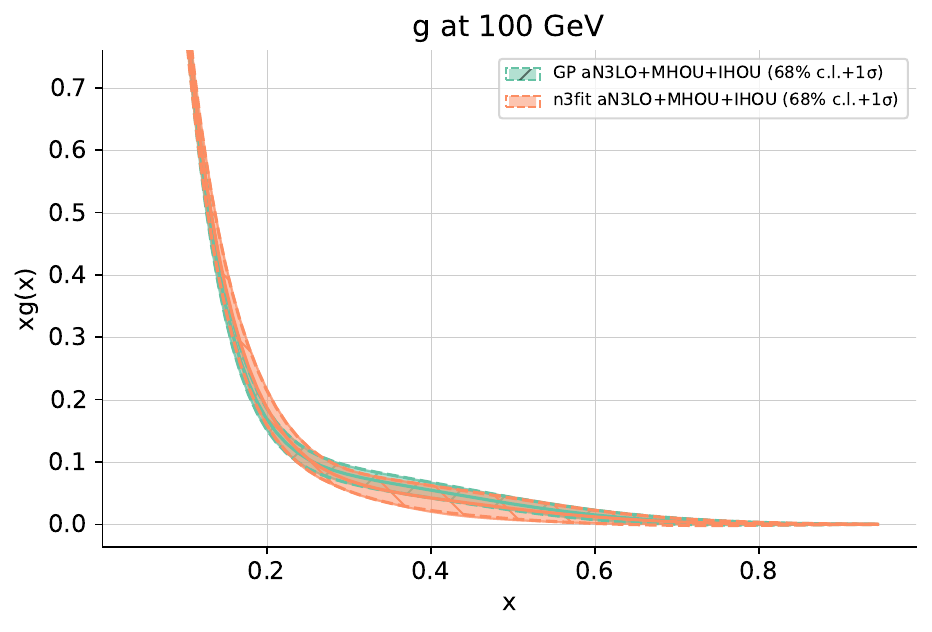}
    \includegraphics[scale=0.38]{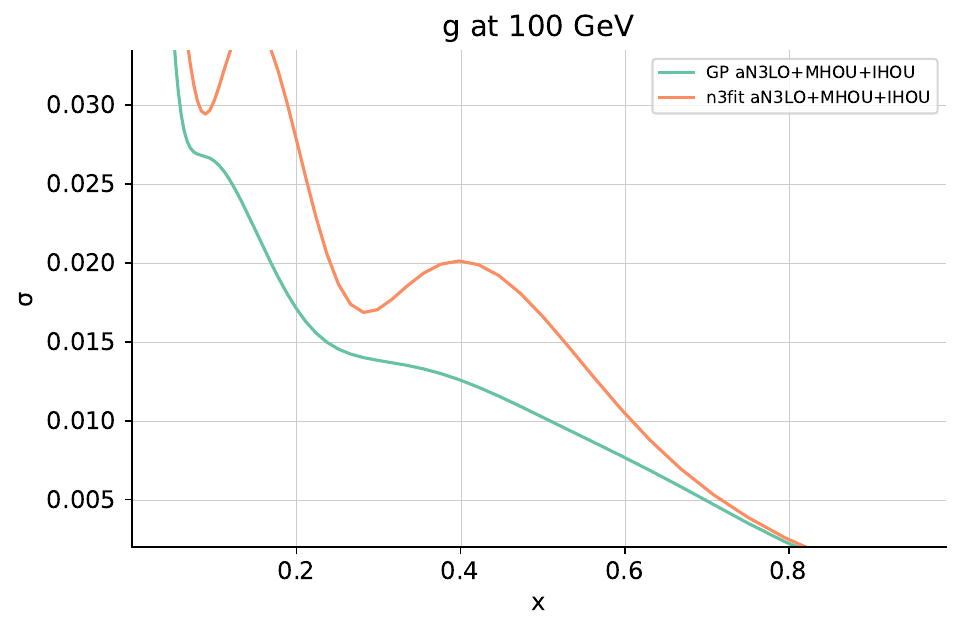}
    \caption{\sf Same as Fig.~\ref{fig:res_real_data_antiquarks_100GeV_log} on a linear scale in $x$,
    showing the absolute PDFs (left) and their absolute uncertainties (right).}
    \label{fig:res_real_data_antiquarks_100GeV_lin}
\end{figure}
\subsection{Results at aN$^3$LO}
In Table~\ref{tab:chi2_real_data} we collect the $\chi^2$ per data point of the GP and {\tt n3fit} 
fits to real data at NNLO, at NNLO with the theory covariance matrix for MHOU, 
and at aN$^3$LO with the theory covariance matrix for MHOU and IHOU.
Focusing first on aN$^3$LO results, the quality of the two fits is comparable: the total $\chi^2$ per data point at aN$^3$LO, 
computed for the mean over replicas, is 1.007 for the GP and 1.045 for \texttt{n3fit}.
At the PDF level we find remarkable agreement between the two sets of results.
In the left panels of Figs.~\ref{fig:res_real_data_antiquarks_100GeV_log} 
and~\ref{fig:res_real_data_antiquarks_100GeV_lin} we report representative plots
comparing the antiquarks and the gluon at $Q=100$~GeV, on a logarithmic scale 
in $x$ normalised to the GP central value and on a linear scale in $x$, respectively:
GP and \texttt{n3fit} results are in agreement within $1\sigma$ in the full $x$ range, 
the only exception being $\bar{d}$ in the far large-$x$ extrapolation region.
PDF uncertainties, plotted in the right panels of Figs.~\ref{fig:res_real_data_antiquarks_100GeV_log} 
and~\ref{fig:res_real_data_antiquarks_100GeV_lin}, appear to be of roughly the same size in the two 
methodologies, with some mild differences in the large-$x$ extrapolation region.

\subsection{Impact of higher order corrections}
\begin{figure}
    \centering
    \includegraphics[width=0.38\textwidth]{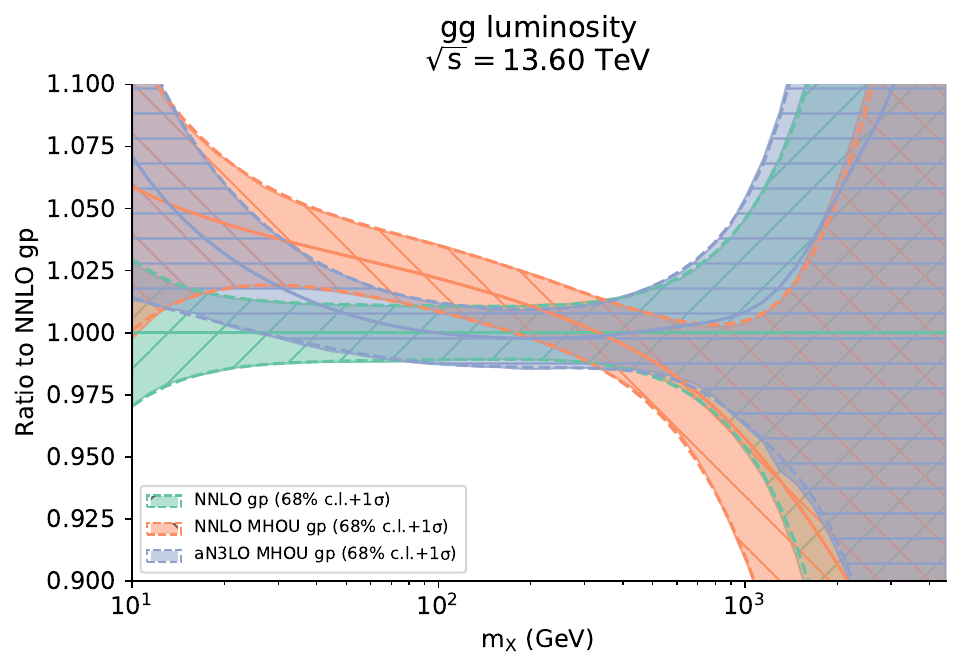}
    \includegraphics[width=0.38\textwidth]{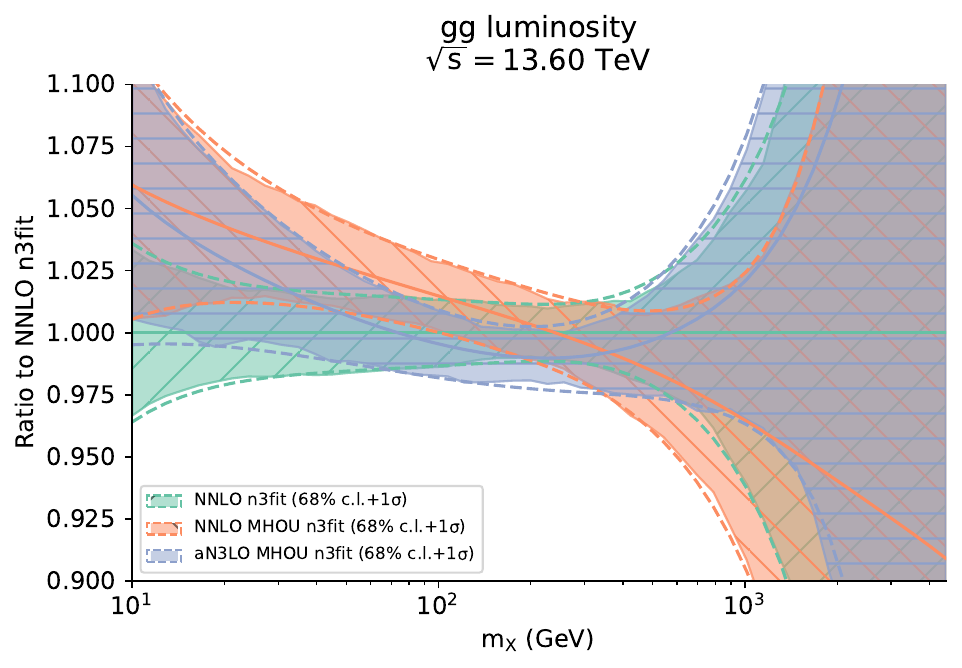}
    \includegraphics[width=0.38\textwidth]{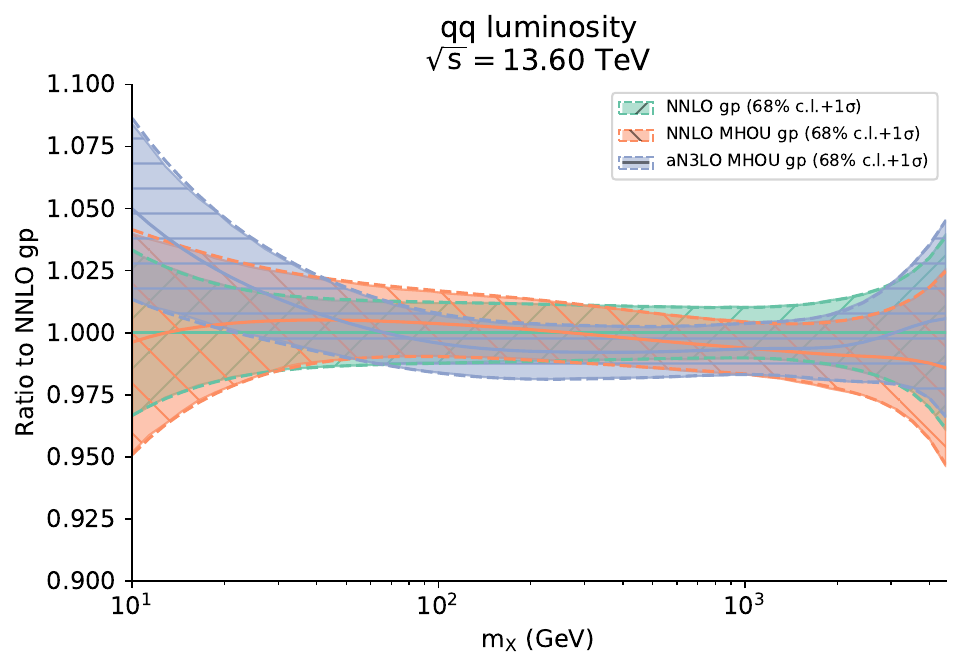}
    \includegraphics[width=0.38\textwidth]{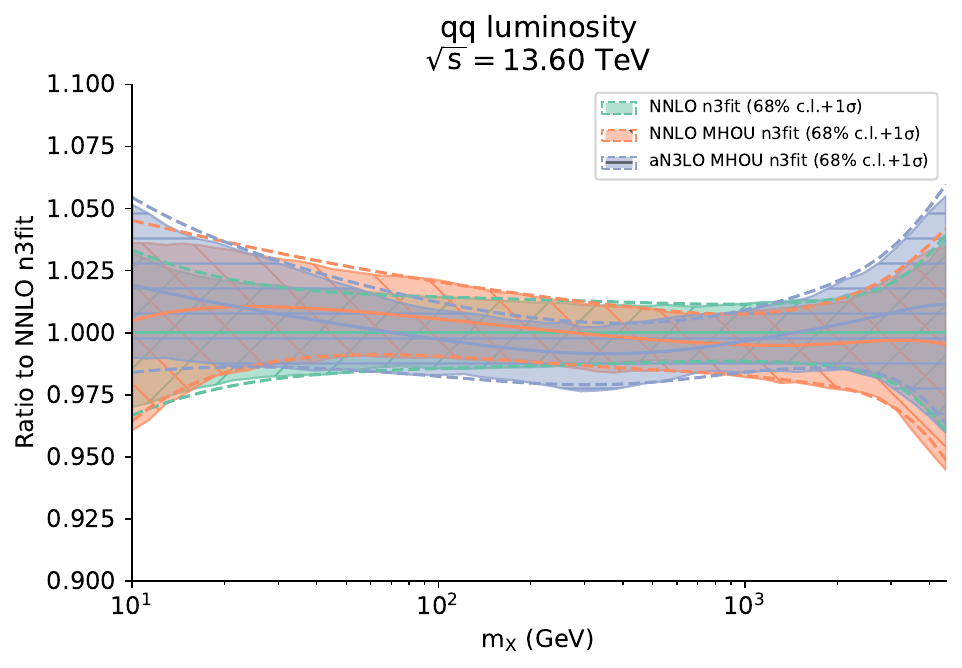}
    \caption{\sf Parton luminosities at $\sqrt{s}=13.6$ TeV as a function of the 
    final-state invariant mass $m_X$, for the GP (left) and {\tt n3fit} (right) fits 
    at NNLO, NNLO+MHOU and aN$^3$LO+MHOU, normalised to the corresponding NNLO fit. 
    Top: gluon-gluon luminosity; bottom: quark-quark luminosity.}
    \label{fig:lumi_pert}
\end{figure}

The impact of MHOU and of the aN$^3$LO corrections on the PDFs can be assessed by inspecting 
Tab.~\ref{tab:chi2_real_data}, and Fig.~\ref{fig:lumi_pert}. 
The fit quality behaves similarly in the two methodologies when including higher order corrections: 
for the GP, the $\chi^2$ decreases from 1.025 to 1.017 when including MHOU, 
down to 1.007 for the full aN$^3$LO results including theory errors; 
a similar pattern can be observed for \texttt{n3fit} results, with slightly higher $\chi^2$ values.
This is expected since, differently from the GP, \texttt{n3fit} implements cross-validation, 
which prevents the $\chi^2$ from reaching the absolute minimum.
Inspecting the luminosity plots of Fig.~\ref{fig:lumi_pert} we observe the same qualitative pattern 
for GP and \texttt{n3fit} results when including higher order corrections, with similar trends 
for both central values and uncertainties.

\begin{table}
    \centering
    \begin{tabular}{lrcccccc}
        \toprule
        & & \multicolumn{3}{c}{GP} & \multicolumn{3}{c}{n3fit} \\
        \cmidrule(lr){3-5} \cmidrule(lr){6-8}
        Dataset & $N_{\rm dat}$ & NNLO & +MHOU & aN$^3$LO & NNLO & +MHOU & aN$^3$LO \\
        \midrule
        SLAC $p$ & 33 & 1.290 & 0.809 & 0.855 & 1.291 & 0.815 & 0.866 \\
        SLAC $d$ & 34 & 0.628 & 0.562 & 0.553 & 0.701 & 0.581 & 0.590 \\
        BCDMS $p$ & 333 & 1.088 & 1.079 & 1.062 & 1.204 & 1.174 & 1.173 \\
        BCDMS $d$ & 248 & 0.928 & 0.909 & 0.921 & 0.980 & 0.958 & 0.972 \\
        CHORUS $\nu$ & 416 & 0.943 & 0.935 & 0.933 & 0.943 & 0.937 & 0.932 \\
        CHORUS $\bar\nu$ & 416 & 0.829 & 0.814 & 0.821 & 0.830 & 0.824 & 0.830 \\
        NuTeV $\nu$ & 39 & 0.391 & 0.380 & 0.352 & 0.350 & 0.334 & 0.326 \\
        NuTeV $\bar\nu$ & 37 & 0.572 & 0.545 & 0.503 & 0.561 & 0.547 & 0.528 \\
        HERA NC 318 GeV $e^-p$ & 159 & 1.437 & 1.427 & 1.447 & 1.474 & 1.461 & 1.476 \\
        HERA NC 225 GeV $e^+p$ & 204 & 1.101 & 1.073 & 1.074 & 1.088 & 1.063 & 1.078 \\
        HERA NC 251 GeV $e^+p$ & 254 & 0.908 & 0.890 & 0.871 & 0.934 & 0.912 & 0.889 \\
        HERA NC 300 GeV $e^+p$ & 70 & 1.021 & 0.928 & 0.844 & 1.135 & 1.008 & 0.879 \\
        HERA NC 318 GeV $e^+p$ & 377 & 1.179 & 1.163 & 1.152 & 1.340 & 1.290 & 1.210 \\
        HERA CC 318 GeV $e^-p$ & 42 & 1.103 & 1.092 & 1.042 & 1.096 & 1.123 & 1.084 \\
        HERA CC 318 GeV $e^+p$ & 39 & 1.316 & 1.316 & 1.294 & 1.395 & 1.356 & 1.314 \\
        HERA charm & 37 & 1.839 & 1.641 & 1.534 & 2.270 & 1.735 & 1.608 \\
        HERA bottom & 26 & 1.419 & 1.087 & 1.078 & 1.452 & 1.128 & 1.131 \\
        \midrule
        Total & 2764 & 1.025 & 1.017 & 1.007 & 1.085 & 1.074 & 1.045 \\
        \bottomrule
    \end{tabular}
    \caption{\sf $\chi^2$ per data point of the GP and {\tt n3fit} fits with fitted charm to real DIS 
    data, at NNLO without (NNLO) and with (+MHOU) the theory covariance matrix for MHOU 
    (7-point prescription), and at aN$^3$LO with the theory covariance matrix for MHOU 
    and IHOU (aN$^3$LO). The $\chi^2$ is computed for the mean over replicas, 
    with the experimental covariance matrix for the NNLO fits, and with the sum of the experimental 
    and of the theory covariance matrix used in the fit for the +MHOU and aN$^3$LO fits, 
    with the NNLO (aN$^3$LO) theory for the NNLO (aN$^3$LO) fits. 
    The total includes the correlations between datasets.}
    \label{tab:chi2_real_data}
\end{table}

\subsection{Impact of positivity: real data fits}
\begin{figure}
    \centering
    \includegraphics[scale=0.38]{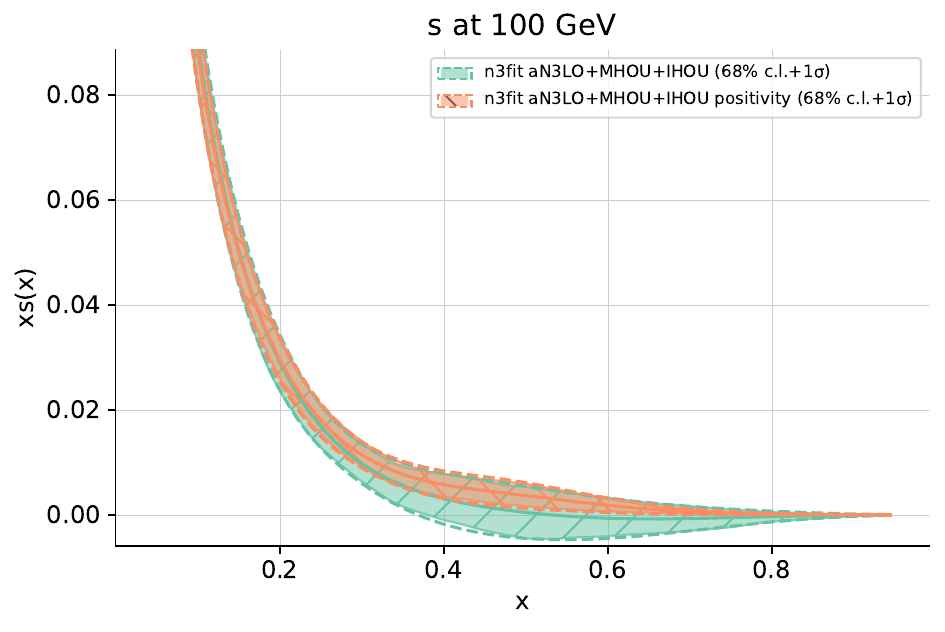}
    \includegraphics[scale=0.38]{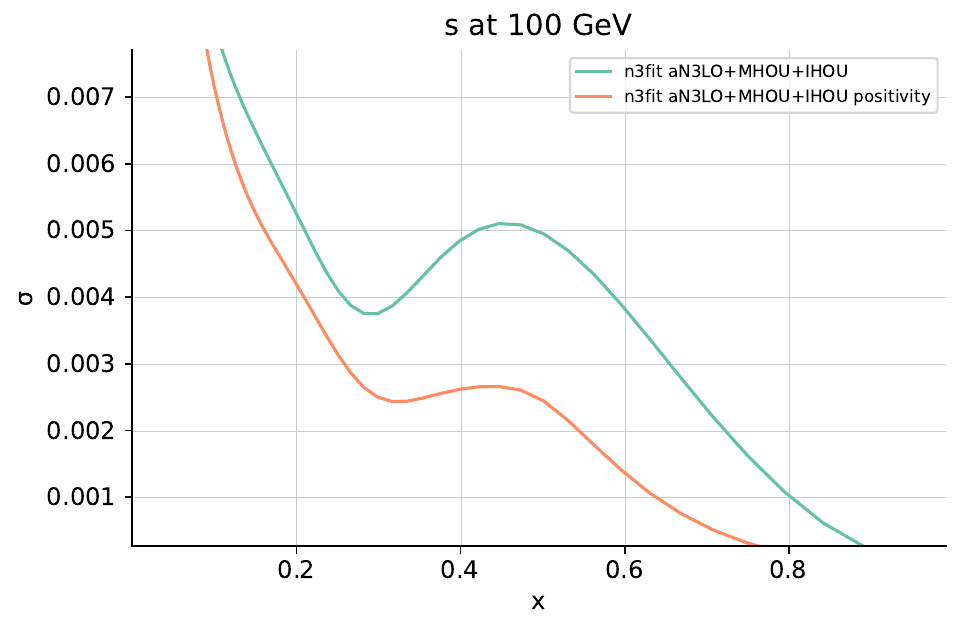}
    \includegraphics[scale=0.38]{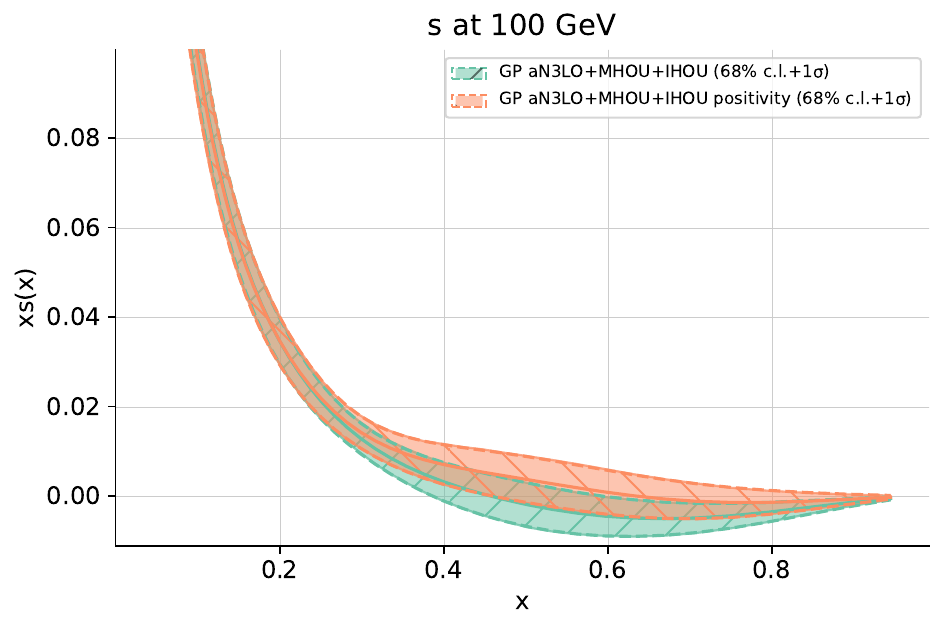}
    \includegraphics[scale=0.38]{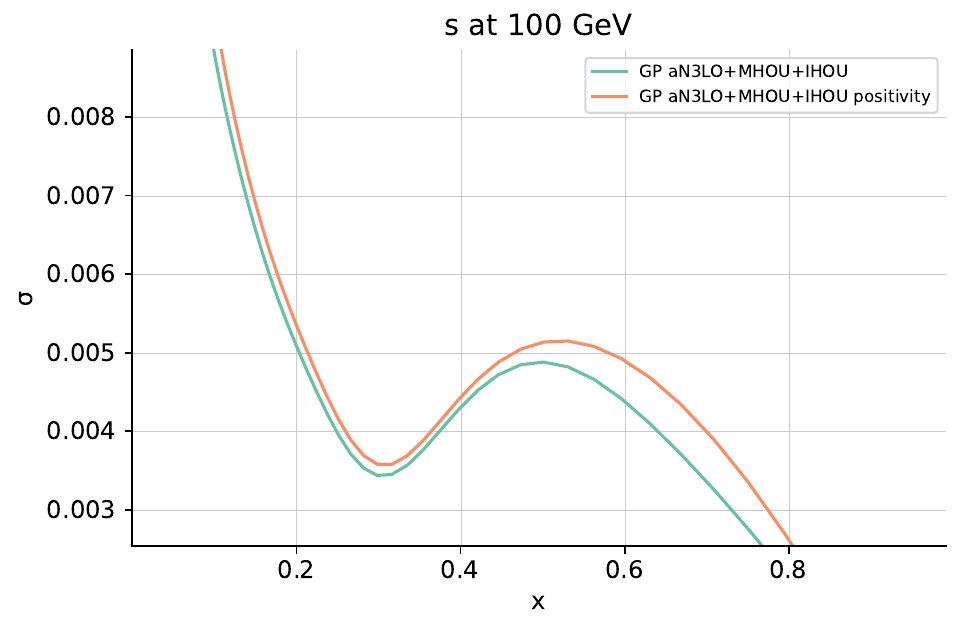}
    \caption{\sf The strange $xs$ at 100 GeV on a linear scale in $x$ from the \texttt{n3fit} (top) and GP (bottom) fits at aN$^3$LO,
    with the theory covariance matrix for MHOU and IHOU, without and with positivity constraints (left),
    and the corresponding absolute uncertainties (right).
    The GP replicas are sampled from the mixture over the hyperparameter samples, Sect.~\ref{sec:gp_posterior}.}
    \label{fig:res_real_data_s_n3fit_pos}
\end{figure}

It is interesting to assess the impact of positivity constraints in the two methodologies.
We find that the different implementations of positivity employed in 
\texttt{n3fit} and GP can induce different effects 
at the PDF level in the large-$x$ extrapolation region.
As an example of this, in Fig.~\ref{fig:res_real_data_s_n3fit_pos} we compare the strange PDF $xs$ 
at $Q=100$~GeV obtained with and without positivity constraints, 
for \texttt{n3fit} (top) and for the GP (bottom).
In the GP fit positivity is imposed through the penalty of Sect.~\ref{sec:positivity}, 
with $\lambda=1$, on the same positivity observables used in \texttt{n3fit}.
Without positivity, $xs$ is poorly constrained by the data for $x\gtrsim 0.3$, and in both fits
it is compatible with zero, with a large fraction of negative replicas:
inspecting the grids we find that at $x=0.5$, 47\% of the \texttt{n3fit} replicas and 64\% of the GP replicas are negative.
Positivity shifts the central value upwards by a similar amount in the two fits,
but it affects uncertainties differently.
In \texttt{n3fit} positivity is imposed replica by replica, all replicas are positive,
and the uncertainty is reduced by about a factor two for $0.3\lesssim x\lesssim 0.6$.
In the GP fit, instead, the uncertainty is essentially unchanged, and a sizable fraction of replicas
is still negative, e.g.\ about 25\% at $x=0.5$.
This is expected, since the penalty acts only on the hyperparameters: 
for given $\theta$ the PDF posterior
is the same Gaussian as without positivity, and the penalty can only favour hyperparameters for which
positivity violations are less likely, rather than remove the negative tail of the distribution.

\clearpage
\newpage

%% file: conclusions.tex
We have presented a determination of the proton PDFs from DIS data based on Gaussian
processes, implemented in the \texttt{colibri} framework. Exploiting the linearity of DIS
predictions, the PDFs are integrated out analytically, and the inference reduces to sampling
the posterior of the 40 hyperparameters of the model, while the PDF uncertainty combines
analytically the GP posterior covariance with the spread over hyperparameters.
Sum rules and the kinematic limit are imposed at the level of the GP 
as additional linear constraints, 
and positivity is included as additional information on the hyperparameters.

Closure tests over 100 independent sets of pseudo-data show that the GP uncertainties are
faithful, and slightly conservative, in the region constrained by the data, with a
normalised bias $R_b\simeq 0.87$--$0.88$ independently of the underlying law. They also
identify where the results are driven by the prior: at small $x$ for the gluon, the singlet 
and the non-singlet combinations such as $T_3$ and $T_8$, 
and at large $x$, where the posterior correlation length makes the GP almost rigid.
The fit to real data at aN$^3$LO, including MHOU and IHOU, has $\chi^2/N_{\rm dat}=1.007$, and 
shows a remarkable agreement with the NNPDF methodology in the region constrained by the data, 
and in the small-$x$ extrapolation region, where the two approaches implement similar priors;
some differences can instead arise in the large-$x$ extrapolation region,   
reflecting the different assumptions of the two models, 
and the different implementation of positivity constraints. 

Several extensions are natural. 
A global analysis including hadronic data is in preparation.
Since in this case theoretical predictions are not linear in the PDFs, 
it will require going beyond the semi-analytical approach used here.
The DIS-only case presented in this paper lays the foundation for this programme, 
and a first global determination based on linearised predictions will soon be available using 
the same framework.
Moreover, since in the GP framework mean and covariance of the PDF posterior are known in closed
form, a tolerance prescription can be introduced analytically, by inflating the
uncertainties without affecting the central values. This provides a novel handle on
the role of tolerance in PDF uncertainties, a recurrent issue in comparisons between
different PDF determinations. Dataset-dependent rescaling of the
uncertainties could also be inferred together with the hyperparameters, providing a Bayesian
handle on data inconsistencies, 
similar to what was recently proposed in Refs.~\cite{Canonero:2026dsc, Reader:2026jpu}.
Finally, the study of alternative kernels whose correlation 
length decreases at large $x$, implementing a more flexible prior
for the large-$x$ extrapolation region, can be easily made in our framework, and will complement 
the future phenomenological studies mentioned above.

\section*{Acknowledgements}
T.G. acknowledges support from the European Union under the MSCA fellowship 
(Grant Agreement N. 101149419) \textit{Bayesian tools for one-dimensional and three-dimensional hadron structure (Bayhadron)}.
During the work for this paper M.U. was supported by the European Research
Council under the European Union’s Horizon 2020 research and innovation Programme (grant agreement
n.950246) and partially supported by the STFC grant ST/T000694/1. M.~U.'s research is currently partially supported by the UKRI grant UKRI4224.
L.M. received
the support of a fellowship from the ``la Caixa''
Foundation (ID 100010434, fellowship code LCF/BQ/PI26/12120014).
L.D.D. is supported by an STFC Consolidated Grant (\mbox{ST/T000600/1}, \mbox{ST/X000494/1}). L.D.D. is also funded by
HADRON-2030. HADRON-2030 receives funding from the European Union’s Horizon Europe research and innovation programme 
under Grant Agreement No.~101292522.

%% file: likelihood_implementation.tex
In this Appendix we describe the numerical implementation of the marginal likelihood
Eq.~\eqref{eq:data_given_theta}, which is evaluated at each step of the sampling of the hyperparameters,
and of the posterior mean and covariance of the PDFs, Eqs.~\eqref{eq:MeanPostData} and~\eqref{eq:CovPostDataBis}.

\paragraph{Log-likelihood.}
The log-likelihood is given by
\begin{align}
\label{eq:log-likelihood}
    \log p\left(  y |  \theta \right) =
    -\frac{1}{2} \log \det \covthdat - \frac{1}{2} r^T \covthdat^{-1} r -\frac{n}{2} \log 2\pi\,,
    \qquad r = y - \FKtab \mbm\,,
\end{align}
with $\covthdat = \FKtab K_{\mbx\mbx}\FKtabT + C_Y$, Eq.~\eqref{eq:covthdatDef}.
Here $y$, $\FKtab$ and $C_Y$ include, in addition to the experimental data, the rows
corresponding to the theoretical constraints of Sect.~\ref{sec:sumrules} (sum rules and kinematic limits),
so that $n$ is the number of data points plus the number of constraints, and $C_Y$ includes the theory
covariance matrix when MHOU and IHOU are accounted for.
We introduce the Cholesky decompositions
\begin{align}
    K_{\mbx\mbx} = L_k L_k^T\,, \qquad
    C_Y = L_y L_y^T\,,
\end{align}
where, since $K_{\mbx\mbx}$ is block diagonal in flavour space (Sect.~\ref{sec:gp_inference}),
$L_k$ is obtained from the Cholesky decomposition of each flavour block separately.
Using the generalised matrix determinant lemma for a square $n\times n$ matrix $A$
\begin{align}
    \det \left(A + U V^T\right) = \det\left(A\right)\det\left(I + V^T A^{-1} U\right) 
\end{align} 
applied to the case $A = C_Y$, $U=V= \FKtab L_k $ we get
\begin{align}
    \log \det \covthdat &= \log\det C_Y + \log \det S\,,
\end{align}
with
\begin{align}
\label{eq:schur}
    S = I + L_k^T \FKtabT C_Y^{-1} \FKtab L_k\,.
\end{align}
Using the Sherman--Morrison--Woodbury formula,
\begin{align}
\label{eq:SMWformula}
    \covthdat^{-1} &= C_Y^{-1} - C_Y^{-1} \FKtab L_k\, S^{-1} \left(\FKtab L_k\right)^T C_Y^{-1}\,.
\end{align}
The only terms which involve the data are
\begin{align}
\label{eq:precomputed}
    &G = \FKtabT C_Y^{-1} \FKtab = W^T W \, \qquad
    h = \FKtabT C_Y^{-1} y = W^T w\,, \qquad \nonumber \\
    &c = y^T C_Y^{-1} y = w^T w\,, \qquad
    \log\det C_Y = 2 \sum_i \log (L_y)_{ii}\,, 
\end{align}
with $W = L_y^{-1}\FKtab$ and $w = L_y^{-1} y$.
These quantities do not depend on the hyperparameters, and are therefore computed once and for all.
$G$ is a matrix of size $n_f n_x \times n_f n_x$, $h$ a vector of size $n_f n_x$ and $c$ a number.
For each value of $\theta$, the prior mean $\mbm$ and the Cholesky factor $L_k$ are computed, together with
\begin{align}
\label{eq:g_zz}
    g = \FKtabT C_Y^{-1} r = h - G\,\mbm\,, \qquad
    r^T C_Y^{-1} r = c - 2\,\mbm^T h + \mbm^T G\,\mbm\,.
\end{align}
The matrix of Eq.~\eqref{eq:schur} is $S = I + L_k^T G L_k$, and its Cholesky decomposition
$S = L_s L_s^T$ gives
\begin{align}
    \log\det S = 2 \sum_i \log (L_s)_{ii}\,.
\end{align}
Using Eq.~\eqref{eq:SMWformula}, the quadratic term is
\begin{align}
\label{eq:quadratic_term}
    r^T \covthdat^{-1} r = r^T C_Y^{-1} r - g^T L_k S^{-1} L_k^T g
    = r^T C_Y^{-1} r - u^T u\,, \qquad
    u = L_s^{-1} L_k^T g\,,
\end{align}
where $u$ is obtained by solving a triangular system.
Inserting these results in Eq.~\eqref{eq:log-likelihood} gives
\begin{align}
\label{eq:log-likelihood-impl}
    \log p\left(  y |  \theta \right) =
    -\frac{1}{2}\left[\log\det C_Y + \log\det S + c - 2\,\mbm^T h + \mbm^T G\,\mbm - u^T u + n\log 2\pi\right]\,.
\end{align}
At each evaluation of the likelihood only matrices of size $n_f n_x$ enter: the cost is dominated by the
Cholesky decompositions of $K_{\mbx\mbx}$ (flavour by flavour) and of $S$, and by the product $L_k^T G L_k$,
and it does not depend on the number of data points.

\paragraph{Posterior mean and covariance.}
The same quantities are used to compute the posterior mean and covariance of the PDFs on a grid $\mbx^*$,
Eqs.~\eqref{eq:MeanPostData} and~\eqref{eq:CovPostDataBis}. Denoting with $K_{\mbx\mbx^*}$ the kernel
between the fit grid and $\mbx^*$, with $Q = L_k^{-1} K_{\mbx\mbx^*}$ and $b = L_k^T g$,
\begin{align}
\label{eq:posterior_impl}
    \mathbf{\tilde m}^* = \mbm^* + \left(L_s^{-1} Q\right)^T \left(L_s^{-1} b\right)\,, \qquad
    \tilde K_{\mbx^*\mbx^*} = K_{\mbx^*\mbx^*} - Q^T Q + \left(L_s^{-1} Q\right)^T \left(L_s^{-1} Q\right)\,.
\end{align}

%% file: biblio.bib
@article{DelDebbio:2021whr,
    author = "Del Debbio, Luigi and Giani, Tommaso and Wilson, Michael",
    title = "{Bayesian approach to inverse problems: an application to NNPDF closure testing}",
    eprint = "2111.05787",
    archivePrefix = "arXiv",
    primaryClass = "hep-ph",
    doi = "10.1140/epjc/s10052-022-10297-x",
    journal = "Eur. Phys. J. C",
    volume = "82",
    number = "4",
    pages = "330",
    year = "2022"
}

@article{Elmer:2026sbp,
    author = "Elmer, Nina and Krippendorf, Sven and Ubiali, Maria",
    title = "{Faithful Uncertainties in ML-Based Inverse Problems: GPs, NNs and NTKs for the Triplet PDF}",
    eprint = "2610.30239",
    archivePrefix = "arXiv",
    primaryClass = "hep-ph",
    month = "10",
    year = "2026"
}

@article{NNPDF:2014otw,
    author = "Ball, Richard D. and others",
    collaboration = "NNPDF",
    title = "{Parton distributions for the LHC Run II}",
    eprint = "1410.8849",
    archivePrefix = "arXiv",
    primaryClass = "hep-ph",
    reportNumber = "EDINBURGH-2014-15, IFUM-1034-FT, CERN-PH-TH-2013-253, OUTP-14-11P, CAVENDISH-HEP-14-11",
    doi = "10.1007/JHEP04(2015)040",
    journal = "JHEP",
    volume = "04",
    pages = "040",
    year = "2015"
}

@article{10.1093/gji/ggz520,
    author = {Valentine, Andrew P and Sambridge, Malcolm},
    title = "{Gaussian process models—I. A framework for probabilistic continuous inverse theory}",
    journal = {Geophysical Journal International},
    volume = {220},
    number = {3},
    pages = {1632-1647},
    year = {2019},
    month = {11},
    issn = {0956-540X},
    doi = {10.1093/gji/ggz520},
    url = {https://doi.org/10.1093/gji/ggz520},
    eprint = {https://academic.oup.com/gji/article-pdf/220/3/1632/31578341/ggz520.pdf},
}

@article{DelDebbio:2024lwm,
    author = "Del Debbio, Luigi and Lupo, Alessandro and Panero, Marco and Tantalo, Nazario",
    title = "{Bayesian solution to the inverse problem and its relation to Backus{\textendash}Gilbert methods}",
    eprint = "2409.04413",
    archivePrefix = "arXiv",
    primaryClass = "hep-lat",
    doi = "10.1140/epjc/s10052-025-13885-9",
    journal = "Eur. Phys. J. C",
    volume = "85",
    number = "2",
    pages = "185",
    year = "2025"
}

@article{Candido:2024hjt,
    author = "Candido, Alessandro and Del Debbio, Luigi and Giani, Tommaso and Petrillo, Giacomo",
    title = "{Bayesian inference with Gaussian processes for the determination of parton distribution functions}",
    eprint = "2404.07573",
    archivePrefix = "arXiv",
    primaryClass = "hep-ph",
    doi = "10.1140/epjc/s10052-024-13100-1",
    journal = "Eur. Phys. J. C",
    volume = "84",
    number = "7",
    pages = "716",
    year = "2024"
}

@article{Medrano:2025cmg,
    author = "Medrano, Yamil Cahuana and Dutrieux, Herv{\'e} and Karpie, Joseph and Orginos, Kostas and Zafeiropoulos, Savvas",
    collaboration = "HadStruc",
    title = "{Gaussian processes for inferring parton distributions}",
    eprint = "2510.21041",
    archivePrefix = "arXiv",
    primaryClass = "hep-lat",
    reportNumber = "JLAB-THY-25-4579",
    doi = "10.1007/JHEP04(2026)182",
    journal = "JHEP",
    volume = "04",
    pages = "182",
    year = "2026"
}

@article{NNPDF:2019ubu,
    author = "Abdul Khalek, Rabah and others",
    collaboration = "NNPDF",
    title = "{Parton Distributions with Theory Uncertainties: General Formalism and First Phenomenological Studies}",
    eprint = "1906.10698",
    archivePrefix = "arXiv",
    primaryClass = "hep-ph",
    reportNumber = "Edinburgh 2019/9, Nikhef/2019-014, TIF-UNIMI-2019-9 DAMTP-2019-24,
  CAVENDISH-HEP-19-11",
    doi = "10.1140/epjc/s10052-019-7401-4",
    journal = "Eur. Phys. J. C",
    volume = "79",
    number = "11",
    pages = "931",
    year = "2019"
}

@article{NNPDF:2019vjt,
    author = "Abdul Khalek, Rabah and others",
    collaboration = "NNPDF",
    title = "{A first determination of parton distributions with theoretical uncertainties}",
    eprint = "1905.04311",
    archivePrefix = "arXiv",
    primaryClass = "hep-ph",
    reportNumber = "CAVENDISH-HEP-19-07, DAMTP-2019-20, Edinburgh 2019/07, Nikhef
  2019-013, TIF-UNIMI-2019-4",
    doi = "10.1140/epjc/s10052-019-7364-5",
    journal = "Eur. Phys. J.",
    volume = "C",
    pages = "79:838",
    year = "2019"
}

@article{NNPDF:2021uiq,
    author = "Ball, Richard D. and others",
    collaboration = "NNPDF",
    title = "{An open-source machine learning framework for global analyses of parton distributions}",
    eprint = "2109.02671",
    archivePrefix = "arXiv",
    primaryClass = "hep-ph",
    reportNumber = "Edinburgh 2021/13, Nikhef-2021-020, TIF-UNIMI-2021-12",
    doi = "10.1140/epjc/s10052-021-09747-9",
    journal = "Eur. Phys. J. C",
    volume = "81",
    number = "10",
    pages = "958",
    year = "2021"
}

@book{books/lib/RasmussenW06,
  author = {Rasmussen, Carl Edward and Williams, Christopher K. I.},
  ee = {https://www.worldcat.org/oclc/61285753},
  isbn = {026218253X},
  pages = {I-XVIII, 1-248},
  publisher = {MIT Press},
  series = {Adaptive computation and machine learning},
  title = {Gaussian processes for machine learning.},
  year = 2006
}

@article{Bailey:2020ooq,
    author = "Bailey, S. and Cridge, T. and Harland-Lang, L. A. and Martin, A. D. and Thorne, R. S.",
    title = "{Parton distributions from LHC, HERA, Tevatron and fixed target data: MSHT20 PDFs}",
    eprint = "2012.04684",
    archivePrefix = "arXiv",
    primaryClass = "hep-ph",
    reportNumber = "IPPP/20/58",
    doi = "10.1140/epjc/s10052-021-09057-0",
    journal = "Eur. Phys. J. C",
    volume = "81",
    number = "4",
    pages = "341",
    year = "2021"
}

@article{Hou:2019efy,
    author = "Hou, Tie-Jiun and others",
    title = "{New CTEQ global analysis of quantum chromodynamics with high-precision data from the LHC}",
    eprint = "1912.10053",
    archivePrefix = "arXiv",
    primaryClass = "hep-ph",
    reportNumber = "MSUHEP-19-025, PITT-PACC-1911, SMU-HEP-19-03",
    doi = "10.1103/PhysRevD.103.014013",
    journal = "Phys. Rev. D",
    volume = "103",
    number = "1",
    pages = "014013",
    year = "2021"
}

@article{NNPDF:2021njg,
    author = "Ball, Richard D. and others",
    collaboration = "NNPDF",
    title = "{The path to proton structure at 1\% accuracy}",
    eprint = "2109.02653",
    archivePrefix = "arXiv",
    primaryClass = "hep-ph",
    reportNumber = "Edinburgh 2021/12, Nikhef-2021-013, TIF-UNIMI-2021-11",
    doi = "10.1140/epjc/s10052-022-10328-7",
    journal = "Eur. Phys. J. C",
    volume = "82",
    number = "5",
    pages = "428",
    year = "2022"
}

@article{NNPDF:2024nan,
    author = "Ball, Richard D. and others",
    collaboration = "NNPDF",
    title = "{The path to $\hbox {N}^3\hbox {LO}$ parton distributions}",
    eprint = "2402.18635",
    archivePrefix = "arXiv",
    primaryClass = "hep-ph",
    reportNumber = "Nikhef-2023-020, TIF-UNIMI-2023-23, Edinburgh 2023/29, CERN-TH-2024-033",
    doi = "10.1140/epjc/s10052-024-12891-7",
    journal = "Eur. Phys. J. C",
    volume = "84",
    number = "7",
    pages = "659",
    year = "2024"
}

@article{Horak:2021syv,
    author = "Horak, Jan and Pawlowski, Jan M. and Rodr\'\i{}guez-Quintero, Jos\'e and Turnwald, Jonas and Urban, Julian M. and Wink, Nicolas and Zafeiropoulos, Savvas",
    title = "{Reconstructing QCD spectral functions with Gaussian processes}",
    eprint = "2107.13464",
    archivePrefix = "arXiv",
    primaryClass = "hep-ph",
    doi = "10.1103/PhysRevD.105.036014",
    journal = "Phys. Rev. D",
    volume = "105",
    number = "3",
    pages = "036014",
    year = "2022"
}

@article{Karpie:2019eiq,
    author = "Karpie, Joseph and Orginos, Kostas and Rothkopf, Alexander and Zafeiropoulos, Savvas",
    title = "{Reconstructing parton distribution functions from Ioffe time data: from Bayesian methods to Neural Networks}",
    eprint = "1901.05408",
    archivePrefix = "arXiv",
    primaryClass = "hep-lat",
    reportNumber = "JLAB-THY-19-2898",
    doi = "10.1007/JHEP04(2019)057",
    journal = "JHEP",
    volume = "04",
    pages = "057",
    year = "2019"
}

@article{Horak:2023xfb,
    author = "Horak, Jan and Pawlowski, Jan M. and Turnwald, Jonas and Urban, Julian M. and Wink, Nicolas and Zafeiropoulos, Savvas",
    title = "{Nonperturbative strong coupling at timelike momenta}",
    eprint = "2301.07785",
    archivePrefix = "arXiv",
    primaryClass = "hep-ph",
    doi = "10.1103/PhysRevD.107.076019",
    journal = "Phys. Rev. D",
    volume = "107",
    number = "7",
    pages = "076019",
    year = "2023"
}

@article{Cruz-Martinez:2026rct,
    author = "Cruz-Martinez, J. M. and Giani, T. and Harland-Lang, L. A.",
    title = "{Assessing the Impact of Fitting Methodology at aN$^3$LO with FPPDF: an Open Source Tool for Extracting Parton Distribution Functions in the Hessian Approach}",
    eprint = "2602.07118",
    archivePrefix = "arXiv",
    primaryClass = "hep-ph",
    month = "2",
    year = "2026"
}

@article{Costantini:2025agd,
    author = {Costantini, Mark N. and Mantani, Luca and Moore, James M. and S{\'a}nchez, Valentina Sch{\"u}tze and Ubiali, Maria},
    title = "{Colibri: A new tool for fast-flying PDF fits}",
    eprint = "2510.03391",
    archivePrefix = "arXiv",
    primaryClass = "hep-ph",
    doi = "10.1140/epjc/s10052-025-15185-8",
    journal = "Eur. Phys. J. C",
    volume = "86",
    number = "1",
    pages = "22",
    year = "2026"
}

@article{Barontini:2025lnl,
    author = "Barontini, Andrea and Costantini, Mark N. and De Crescenzo, Giovanni and Forte, Stefano and Ubiali, Maria",
    title = "{Evaluating the faithfulness of PDF uncertainties in the presence of inconsistent data}",
    eprint = "2503.17447",
    archivePrefix = "arXiv",
    primaryClass = "hep-ph",
    reportNumber = "TIF-UNIMI-2025-7",
    month = "3",
    year = "2025"
}

@inproceedings{Bruning:2025pmh,
    author = {Br{\"u}ning, Oliver and Zerlauth, Markus},
    title = "{LHC operation and the High-Luminosity LHC upgrade project}",
    booktitle = "{CERN Accelerator School course: Advanced Accelerator Physics}",
    eprint = "2505.03535",
    archivePrefix = "arXiv",
    primaryClass = "physics.acc-ph",
    month = "5",
    year = "2025"
}

@inproceedings{Chen:2022pzc,
    author = "Chen, Thomas Y. and Dey, Biprateep and Ghosh, Aishik and Kagan, Michael and Nord, Brian and Ramachandra, Nesar",
    title = "{Interpretable Uncertainty Quantification in AI for HEP}",
    booktitle = "{Snowmass 2021}",
    eprint = "2208.03284",
    archivePrefix = "arXiv",
    primaryClass = "hep-ex",
    reportNumber = "FERMILAB-FN-1179-SCD, FERMILAB-FN-1179-SCD; arXiv:2208.03284 oai:inspirehep.net:2132723",
    doi = "10.2172/1886020",
    month = "8",
    year = "2022"
}

@article{DelDebbio:2026abr,
    author = "Del Debbio, Luigi",
    title = "{Some inverse problems in particle physics}",
    eprint = "2606.08316",
    archivePrefix = "arXiv",
    primaryClass = "hep-lat",
    doi = "10.1140/epjs/s11734-026-02466-w",
    journal = "Eur. Phys. J. ST",
    volume = "235",
    number = "17",
    pages = "3795--3846",
    year = "2026"
}

@inproceedings{Ubiali:2024pyg,
    author = "Ubiali, Maria",
    title = "{Parton Distribution Functions and Their Impact on Precision of the Current Theory Calculations}",
    eprint = "2404.08508",
    archivePrefix = "arXiv",
    primaryClass = "hep-ph",
    month = "4",
    year = "2024"
}

@article{Ball:2026dyb,
    author = "Ball, Richard D. and Giani, Tommaso and Hekhorn, Felix and Hoeve, Jaco ter and Rabemananjara, Tanjona R. and Rojo, Juan and Stegeman, Roy and Ubiali, Maria",
    title = "{Parton distribution functions and theory parameters: an NNPDF perspective}",
    eprint = "2602.24005",
    archivePrefix = "arXiv",
    primaryClass = "hep-ph",
    month = "2",
    year = "2026"
}

@article{Forte:2002fg,
    author = "Forte, Stefano and Garrido, Lluis and Latorre, Jose I. and Piccione, Andrea",
    title = "{Neural network parametrization of deep inelastic structure functions}",
    eprint = "hep-ph/0204232",
    archivePrefix = "arXiv",
    reportNumber = "GEF-TH-3-02, RM3-TH-02-01",
    doi = "10.1088/1126-6708/2002/05/062",
    journal = "JHEP",
    volume = "05",
    pages = "062",
    year = "2002"
}

@article{DelDebbio:2007ee,
    author = "Del Debbio, Luigi and Forte, Stefano and Latorre, Jose I. and Piccione, Andrea and Rojo, Joan",
    collaboration = "NNPDF",
    title = "{Neural network determination of parton distributions: The Nonsinglet case}",
    eprint = "hep-ph/0701127",
    archivePrefix = "arXiv",
    reportNumber = "UB-ECM-PF-06-17, IFUM-882-FT, GEF-TH-01-2007",
    doi = "10.1088/1126-6708/2007/03/039",
    journal = "JHEP",
    volume = "03",
    pages = "039",
    year = "2007"
}

@article{Ball:2008by,
    author = "Ball, Richard D. and Del Debbio, Luigi and Forte, Stefano and Guffanti, Alberto and Latorre, Jose I. and Piccione, Andrea and Rojo, Juan and Ubiali, Maria",
    collaboration = "NNPDF",
    title = "{A Determination of parton distributions with faithful uncertainty estimation}",
    eprint = "0808.1231",
    archivePrefix = "arXiv",
    primaryClass = "hep-ph",
    reportNumber = "EDINBURGH-2008-25, IFUM-923-FT, FREIBURG-2008-08",
    doi = "10.1016/j.nuclphysb.2008.09.037",
    journal = "Nucl. Phys. B",
    volume = "809",
    pages = "1--63",
    year = "2009",
    note = "[Erratum: Nucl.Phys.B 816, 293 (2009)]"
}

@article{Barontini:2023vmr,
    author = "Barontini, Andrea and Candido, Alessandro and Cruz-Martinez, Juan M. and Hekhorn, Felix and Schwan, Christopher",
    title = "{Pineline: Industrialization of high-energy theory predictions}",
    eprint = "2302.12124",
    archivePrefix = "arXiv",
    primaryClass = "hep-ph",
    reportNumber = "TIF-UNIMI-2023-4, CERN-TH-2023-021",
    doi = "10.1016/j.cpc.2023.109061",
    journal = "Comput. Phys. Commun.",
    volume = "297",
    pages = "109061",
    year = "2024"
}

@article{Costantini:2024wby,
    author = "Costantini, Mark N. and Madigan, Maeve and Mantani, Luca and Moore, James M.",
    title = "{A critical study of the Monte Carlo replica method}",
    eprint = "2404.10056",
    archivePrefix = "arXiv",
    primaryClass = "hep-ph",
    doi = "10.1007/JHEP12(2024)064",
    journal = "JHEP",
    volume = "12",
    pages = "064",
    year = "2024"
}

@article{Costantini:2026sel,
    author = "Costantini, Mark N.",
    title = "{Propagating data noise through the fit: the Monte Carlo replica distribution}",
    eprint = "2606.28492",
    archivePrefix = "arXiv",
    primaryClass = "hep-ph",
    month = "6",
    year = "2026"
}

@article{Harland-Lang:2024kvt,
    author = "Harland-Lang, L. A. and Cridge, T. and Thorne, R. S.",
    title = "{A stress test of global PDF fits: closure testing the MSHT PDFs and a first direct comparison to the neural net approach}",
    eprint = "2407.07944",
    archivePrefix = "arXiv",
    primaryClass = "hep-ph",
    reportNumber = "DESY-24-101",
    doi = "10.1140/epjc/s10052-025-13934-3",
    journal = "Eur. Phys. J. C",
    volume = "85",
    number = "3",
    pages = "316",
    year = "2025"
}

@article{Haussmann:2026gbi,
    author = "Hau{\ss}mann, Manuel and Winterhalder, Ramon and Ubiali, Maria",
    title = "{Uncertainty in Physics and AI: Taxonomy, Quantification, and Validation}",
    eprint = "2605.10378",
    archivePrefix = "arXiv",
    primaryClass = "stat.ML",
    reportNumber = "TIF-UNIMI-2026-6",
    month = "5",
    year = "2026"
}

@article{MLgenUQ1,
  author = {Gawlikowski, J. and Tassi, C. R. N. and Ali, M. and others},
  title = {A survey of uncertainty in deep neural networks},
  journal = {Artificial Intelligence Review},
  volume = {56},
  number = {Suppl 1},
  pages = {1513--1589},
  year = {2023},
  doi = {10.1007/s10462-023-10562-9}
}

@misc{MLgenUQ2,
  author = {Fakour, Fahimeh and Mosleh, Ali and Ramezani, Ramin},
  title = {A Structured Review of Literature on Uncertainty in Machine Learning \& Deep Learning},
  year = {2024},
  howpublished = {\href{https://arxiv.org/abs/2406.00332}{arXiv:2406.00332 [cs.LG]}},
  eprint = {2406.00332},
  archivePrefix = {arXiv},
  primaryClass = {cs.LG}
}

@inproceedings{MLgenU3,
  author = {St{\aa}hl, N. and Falkman, G. and Karlsson, A. and Mathiason, G.},
  title = {Evaluation of Uncertainty Quantification in Deep Learning},
  booktitle = {Information Processing and Management of Uncertainty in Knowledge-Based Systems: 18th International Conference, {IPMU} 2020, Lisbon, Portugal, June 15--19, 2020, Proceedings, Part I, vol. 1237, pp. 556--568},
  year = {2020},
  doi = {10.1007/978-3-030-50146-4_41}
}

@article{Buckley:2014ana,
    author = "Buckley, Andy and Ferrando, James and Lloyd, Stephen and Nordstr{\"o}m, Karl and Page, Ben and R{\"u}fenacht, Martin and Sch{\"o}nherr, Marek and Watt, Graeme",
    title = "{LHAPDF6: parton density access in the LHC precision era}",
    eprint = "1412.7420",
    archivePrefix = "arXiv",
    primaryClass = "hep-ph",
    reportNumber = "GLAS-PPE-2014-05, MCNET-14-29, IPPP-14-111, DCPT-14-222",
    doi = "10.1140/epjc/s10052-015-3318-8",
    journal = "Eur. Phys. J. C",
    volume = "75",
    pages = "132",
    year = "2015"
}

@misc{jax2018github,
  author = {Bradbury, James and Frostig, Roy and Hawkins, Peter and Johnson, Matthew James and Leary, Chris and Maclaurin, Dougal and Necula, George and Paszke, Adam and Vander{P}las, Jake and Wanderman-{M}ilne, Skye and Zhang, Qiao},
  title = {{JAX}: composable transformations of {P}ython+{N}um{P}y programs},
  howpublished = {\url{http://github.com/jax-ml/jax}},
  version = {0.3.13},
  year = {2018}
}

@misc{deepmind2020jax,
  title = {The {D}eep{M}ind {JAX} {E}cosystem},
  author = {DeepMind and others},
  howpublished = {\url{http://github.com/google-deepmind}},
  year = {2020}
}

@article{Buchner:2021cql,
    author = "Buchner, Johannes",
    title = "{UltraNest - a robust, general purpose Bayesian inference engine}",
    eprint = "2101.09604",
    archivePrefix = "arXiv",
    primaryClass = "stat.CO",
    doi = "10.21105/joss.03001",
    journal = "J. Open Source Softw.",
    volume = "6",
    number = "60",
    pages = "3001",
    year = "2021"
}

@article{Cabezas:2024blackjax,
    author = "Cabezas, Alberto and Corenflos, Adrien and Lao, Junpeng and Louf, R{\'e}mi",
    title = "{BlackJAX: Composable Bayesian inference in JAX}",
    eprint = "2402.10797",
    archivePrefix = "arXiv",
    primaryClass = "cs.MS",
    year = "2024"
}

@article{Ball:2009qv,
    author = "Ball, Richard D. and Del Debbio, Luigi and Forte, Stefano and Guffanti, Alberto and Latorre, Jose I. and Rojo, Juan and Ubiali, Maria",
    collaboration = "NNPDF",
    title = "{Fitting Parton Distribution Data with Multiplicative Normalization Uncertainties}",
    eprint = "0912.2276",
    archivePrefix = "arXiv",
    primaryClass = "hep-ph",
    doi = "10.1007/JHEP05(2010)075",
    journal = "JHEP",
    volume = "05",
    pages = "075",
    year = "2010"
}

@article{Cruz-Martinez:2026aqe,
    author = "Cruz-Martinez, Juan M. and Giani, Tommaso and Rabemananjara, Tanjona R.",
    title = "{Hyperoptimisation algorithm for the next generation of PDF determinations: ensemble regression with an unbiased selection model}",
    eprint = "2605.31482",
    archivePrefix = "arXiv",
    primaryClass = "hep-ph",
    doi = "10.1007/JHEP09(2026)143",
    journal = "JHEP",
    volume = "09",
    pages = "143",
    year = "2026"
}

@article{Hoffman:2011ukg,
  title={The No-U-Turn sampler: adaptively setting path lengths in Hamiltonian Monte Carlo.},
  author={Hoffman, Matthew D and Gelman, Andrew and others},
  journal={J. Mach. Learn. Res.},
  volume={15},
  number={1},
  pages={1593--1623},
  year={2014}
}

@article{Canonero:2026dsc,
    author = "Canonero, Enzo and Cowan, Glen and Brown, Georgia and Abdolmaleki, Hamed and Giuli, Francesco and Glazov, Alexander and Hautmann, Francesco and Olness, Fredrick and Starovoitov, Pavel and Zenaiev, Oleksandr",
    title = "{Impact of errors-on-errors on the PDF determination from combined HERA data}",
    eprint = "2611.22891",
    archivePrefix = "arXiv",
    primaryClass = "hep-ex",
    month = "11",
    year = "2026"
}

@article{Reader:2026jpu,
    author = "Reader, M. and Cridge, T. and Harland-Lang, L. A. and Thorne, R. S.",
    title = "{Understanding Uncertainties in Global PDF Fits: Beyond Conventional Error Treatments}",
    eprint = "2612.13628",
    archivePrefix = "arXiv",
    primaryClass = "hep-ph",
    month = "12",
    year = "2026"
}
